\documentclass{article}
\usepackage{microtype}
\usepackage{graphicx}
\usepackage{subfigure}
\usepackage{booktabs,array}
\usepackage{amsmath,amssymb}
\usepackage{hyperref}

\usepackage[accepted]{mlsys2025}
\makeatletter
\renewcommand{\Notice@String}{Preprint.}
\makeatother

\usepackage{xcolor}
\definecolor{mydarkblue}{rgb}{0,0.08,0.45}
\usepackage{xspace}

\newcommand{\sysname}{BRACE}
\newcommand{\sys}{\textsc{\sysname}\xspace}
\newcommand{\sysfull}{\textsc{\sysname}\,(Full)\xspace}   %
\newcommand{\systitle}{\sysname: Distortion-Budgeted KV-Cache Communication and Repair for Efficient Multi-Agent LLM Serving}
\newcommand{\sysrunningtitle}{\sysname: Distortion-Budgeted KV-Cache Communication and Repair}

\newcommand{\rtext}{\textsc{Text}\xspace}
\newcommand{\rzero}{\textsc{Zero}\xspace}

\definecolor{simphred}{RGB}{200,16,16}
\definecolor{tbdorange}{RGB}{214,110,0}

\newcommand{\xx}{$\times$\xspace}       %
\newcommand{\ci}[2]{$[#1,\,#2]$}        %

\definecolor{evalpendingred}{RGB}{176,42,25}
\definecolor{evalverifyviolet}{RGB}{105,48,145}

\space
\space
\space

\mlsystitlerunning{\sysrunningtitle}

\begin{document}

\twocolumn[
\mlsystitle{\systitle}
\mlsyssetsymbol{equal}{*}

\begin{mlsysauthorlist}
\mlsysauthor{Xiangchen Li}{aff0}
\mlsysauthor{Falong Fan}{aff2}
\mlsysauthor{Saeid Ghafouri}{aff4}
\mlsysauthor{Farhana Amin}{aff1}
\mlsysauthor{Mona Moghadampanah}{aff1}
\mlsysauthor{Harpreet Dhillon}{aff1}
\mlsysauthor{Dimitrios S. Nikolopoulos}{aff1}
\end{mlsysauthorlist}

\mlsysaffiliation{aff0}{Department of Electrical and Computer Engineering, Virginia Tech, Blacksburg, VA 24060, USA}
\mlsysaffiliation{aff1}{Department of Computer Science, Virginia Tech, Blacksburg, VA 24060, USA}
\mlsysaffiliation{aff2}{Department of Electrical and Computer Engineering, University of Virginia, Charlottesville, VA 22904, USA}
\mlsysaffiliation{aff4}{School of Electronics, Electrical Engineering and Computer Science, Queen's University Belfast, Belfast, Northern Ireland}

\mlsyscorrespondingauthor{Xiangchen Li}{\mbox{lixiangchen@vt.edu}}
\mlsyskeywords{Large Language Model, Inference, KV Cache, Agentic workflow, Multi-agent Systems}
\space

\vskip 0.3in

\begin{abstract}
Multi-agent LLMs repeatedly prefill messages whose KV caches their
senders have already computed. Reusing those caches unchanged saves
work but can change a receiver's answer under a different context. We present \sys, built on a read-level distortion model that measures normalized, attention-weighted value error under cross-context KV reuse. We validate the model against executed repairs. Offline, \sys trains a token scorer from sender-side statistics and fits a read-specific distortion predictor using context signatures and repair profiles. At runtime, it uses these estimates to choose text transfer or selective KV repair for each message read, minimizing estimated communication and recomputation cost under per-read and average predicted-distortion limits.
In a Llama-3.1-8B debate, repairing only 10\% of message tokens achieves
77.3\% accuracy versus 77.7\% with text prefill. In a loaded A100
prefill pool with the same model, \sys raises peak SLO goodput by
1.73\xx against prefix-cached text and reduces p95 time to first token
from 341 to 117\,ms at 18.7 offered requests/s, a 66\% reduction.
\space
\end{abstract}
]

\printAffiliationsAndNotice{}

\section{Introduction}\label{sec:intro}

\begin{figure*}[t]
\begin{minipage}[t]{.49\textwidth}
\centering
\includegraphics[scale=0.7]{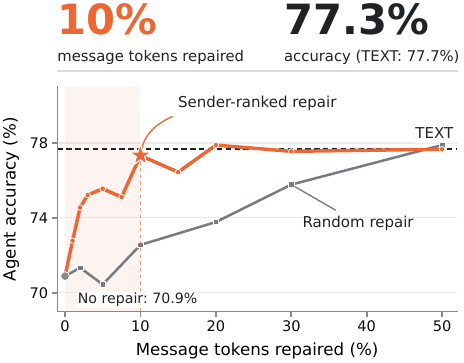}
\caption{Three-agent Llama-3.1-8B debate: 10\% ranked token repair
achieves 77.3\% accuracy versus 77.7\% for \rtext.}
\label{fig:teaser}
\end{minipage}\hfill
\begin{minipage}[t]{.49\textwidth}
\centering
\includegraphics[scale=0.75]{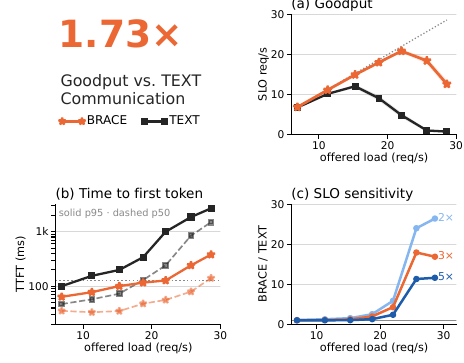}
\caption{Loaded A100 prefill-pool goodput, TTFT, and SLO sensitivity:
\sys raises peak SLO goodput by 1.73\xx.}
\label{fig:eval-serving}
\end{minipage}
\end{figure*}

Large language model applications increasingly use teams of agents with
private contexts to divide work and exchange results~\citep{hong2024metagpt,
qian2024chatdev,wu2024autogen,fourney2024magentic}. Each hand-off asks a
receiver to read a message that another agent has already generated. The
sender has computed that message's key--value (KV) cache, yet the receiver
normally prefills the message again after its own private context.

This repeated computation can be substantial. In a three-agent GSM8K
debate on Llama-3.1-8B, the authors of earlier messages had already
encoded about three quarters of a second-round receiver's prompt. Even
with the receiver's own history prefix-cached, its peers' messages
require 594 prefill token passes, exceeding its 420 generated tokens in
linear-layer work under a modeled layout. Dependent hand-offs place each
receiver's prefill on the task's critical path, while repeated message
reads consume capacity in
prefill pools~\citep{zhong2024distserve,qin2025mooncake}.

Reusing the sender's cache would remove much of that work: the receiver
would skip the message's prefill computation outright, and the saving
compounds with every additional round and agent, because each read of a
peer message otherwise repeats the same computation. But the cache
reflects the sender's context:
above the first layer, its keys and values depend on preceding tokens.
Outright reuse reduces agent accuracy from 77.7\% with text prefill to
70.9\% ($-$6.8 points, 95\% confidence interval \ci{-10.0}{-3.6}); one
answer in four also changes. The opportunity is therefore to retain the
computational benefit of reuse while repairing the context-dependent error.

Exact prefix caching avoids stale states, but shares work only when
prefixes match~\citep{
kwon2023vllm,zheng2024sglang,pan2025kvflow}. Placing a shared
transcript first can create such matches when readers see the same
messages in the same order, but changes their prompts. Overlapping
handoffs with incremental prefill can hide some waiting while still
re-encoding messages~\citep{fang2026flashagents}. Reusing the sender's
cache under a different private prefix requires another approach.

Cross-context reuse and adaptation offer several paths. Prompt
Choreography~\citep{bai2026choreography} and
LatentMAS~\citep{zou2026latentmas} reuse cached representations under new
contexts; Cache-to-Cache~\citep{fu2026c2c} learns a projector, while
KVCOMM~\citep{ye2025kvcomm} estimates context-dependent corrections from
stored examples. These methods motivate a complementary question: can
selective recomputation repair a sender's cache without adapting the
serving model or fully prefilling each read?

Selective-repair methods use fixed positions or profiled layers~\citep{
hu2025epic,liu2026droidspeak}, or inspect the cache under a receiver's
context before choosing tokens~\citep{yao2025cacheblend}. Cache-Craft~\citep{
agarwal2025cachecraft} ranks tokens in persistent RAG chunks using
attention statistics stored with their caches. RelayCaching~\citep{
geng2026relaycaching} combines sender-side influence with receiver-side
deviation detection; its receiver re-prefill all message tokens before the final
repair set is known. For agent messages generated at run time, a useful
alternative is to rank tokens once at the sender and fix each reader's
repair set before transfer.

Repair must also pay for moving the cache. CacheGen~\citep{liu2024cachegen}
adapts KV compression to network conditions and can fall back to text;
it addresses transport rather than how much of a stale message to
recompute under a reader-specific distortion constraint. Taken together,
these paths leave a serving decision: for each message read, when should
an agent send text, and when should it transfer KV and repair selected
tokens and layers under a distortion budget?

We present \sys, a read-level controller for this decision. We define
\emph{communication distortion} for a message read as attention-weighted
value error relative to fresh receiver KV, normalized by the value energy
of that read. This metric trains a sender-side token scorer and a
read-specific distortion predictor. The scorer gives one repair order for
multiple readers; the predictor estimates the remaining distortion of
each token-fraction and layer-depth plan. \sys then compares text prefill
with KV transfer and selective repair under per-read and average
predicted-distortion limits. To our knowledge, \sys is the first
cross-context KV communication framework to connect a read-level
distortion metric and a fixed-weight attention-error bound to online
transfer-and-repair decisions with provable per-read and long-run
predicted-distortion control. These are representation-error limits; we
evaluate answer quality separately. In the Llama-3.1-8B debate pilot of
Figure~\ref{fig:teaser}, repairing the sender-ranked 10\% of message tokens
achieves 77.3\% accuracy against 77.7\% for text prefill. In the separate
loaded A100 prefill-pool experiment of Figure~\ref{fig:eval-serving}, the
complete policy raises peak goodput under a time-to-first-token SLO by
1.73\xx against prefix-cached text.

Across five models, sender ranking at a fixed 15\% full-depth repair
fraction reduces first-eight-token KL divergence by 1.3--2.2\xx relative
to EPIC and CacheBlend selection rules in a common executor. On 593
held-out Qwen3-32B receiver prompts, \sys at budget 0.1 matches text
prefill's 69.3\% pooled accuracy point estimate and lowers answer change
from 18.7\% with full reuse to 5.7\%. At matched achieved distortion,
cost-model replay on four exploratory models shows 7--32\% lower message
cost than hindsight static-plan mixtures at budgets 0.1 and 0.2 under a
300\,GB/s link preset.

Our contributions are:
\begin{itemize}
\item \textbf{An adaptive repair framework for multi-agent communication
(\S\ref{sec:design-overview}).} We build \sys, a read-level framework that
combines text prefill with sender-KV reuse and selective recomputation. 
\item \textbf{A distortion contract with provable budget control
(\S\ref{sec:design-contract}, \S\ref{sec:controlplane}).} We define
normalized, attention-weighted value error for each read and bound its
fixed-weight attention-output effect. A per-read predicted cap and an
online virtual queue bound long-run mean predicted distortion; under
conditional calibration, the cumulative bound extends to expected
realised distortion.
\item \textbf{Sender-side prediction and cap-conditioned ladders
(\S\ref{sec:ranking}, \S\ref{sec:design-ladders}).} A learned sender scorer
provides one token order across readers; a read-specific amplitude and an
executed-repair profile predict each plan's residual distortion. Repair
ladders organize feasible fraction--depth plans before transfer.
\item \textbf{Online cost-aware allocation and serving validation
(\S\ref{sec:controlplane}, \S\ref{sec:eval}).} A per-sender
drift-plus-penalty state prices predicted distortion when choosing among
cap-feasible text and cache plans, accounting for transfer and repair
cost. Executed reads and a loaded prefill pool test receiver fidelity
and serving gains.
\end{itemize}
\space
\section{System Design}\label{sec:design}

\begin{figure*}[t]
\centering
\includegraphics[scale=0.4]{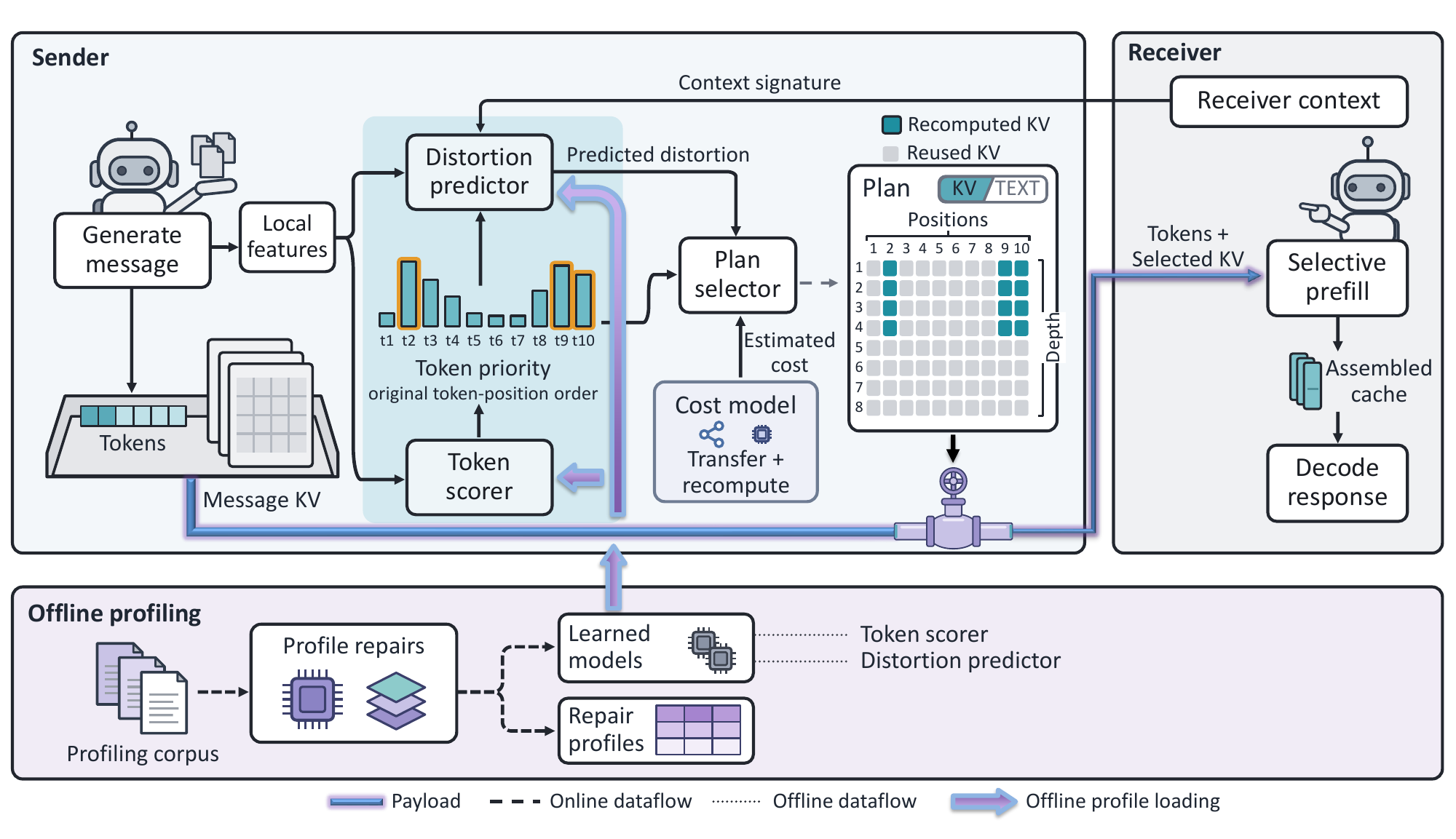}
\caption{Overview of \sys.}
\label{fig:system-overview}
\end{figure*}

Shown in Figure~\ref{fig:system-overview}, \sys chooses text transfer
or selective KV repair for each read by pricing cache movement and
recomputation. Its normalized value-error
contract bounds fixed-weight attention-output error. Sender-side ranking
and read-specific prediction fix each reader's token--layer plan before
transfer. The planner enforces a per-read predicted-distortion cap,
while an online queue provably bounds long-run average predicted
distortion.

\subsection{Overview and Operating Model}\label{sec:design-overview}

Agents share model weights and compatible tokenization, but maintain
different contexts: system instructions, tools, retrieved material, and
conversation histories. A sender $s_j$ generates a message under context
$C_{s_j}$; write $M_j$ for its cache-bearing token span and $n_j$ for that
span's length. We call the sender-produced cache \emph{stale} when it is
reused under a reader's different preceding context; \emph{fresh} denotes
the cache obtained by fully prefilling the message under that reader's
context. A \emph{read} $(r,j)$ is one
consumption of $M_j$ by reader $r$; different readers and repeated
consumptions are separate reads. $x_{rj}$ denotes the repair plan assigned to read $(r,j)$. The \rtext path sends token identifiers
and prefills the message under the reader's context. The \rzero path
reuses the sender's cache throughout. Partial repair recomputes the KV
cells specified by a plan and reuses all remaining cells. We call \rzero
and partial repair cache-based plans because they transfer sender KV. Content without a sender cache, including external tool results,
uses \rtext path. 

\sys divides work between offline preparation and online serving. Offline,
it fits a token scorer, a read-distortion predictor, and kernel cost
constants, then compiles repair profiles into search structures. Online,
each agent publishes a context signature when its context changes. At
message completion, the sender ranks tokens once, predicts distortion for
each known reader, and selects that reader's repair plan using its link state and
the sender's current queue. Different readers may receive different plans of
fractions and depths from the same token order. After transfer, the receivers execute their plans by partially refreshing the cache of selected tokens in the message, for a certain depth of layers. This interface depends on
messages and contexts; it requires no agent roles, task labels, or fixed
communication topology, which means the \sys can be easily applied to all MAS.

\subsection{Repair Plans}\label{sec:design-plans}

The unit of repair is a \emph{cell}: the key and value vectors for one
token at one decoder layer, including all KV heads. The model has $L$
decoder layers, indexed from $0$ to $L-1$ in forward-execution order.
Recomputing the KV vectors of token $t$ at layer $l>0$ requires its input
hidden state, obtained by executing the preceding decoder layers for that
token. Since \sys does not transfer intermediate hidden states from the
sender, a token designated for KV recomputation must be processed from
layer $0$ through its assigned stopping layer.

Let $\hat s_t$ denote the predicted priority for recomputing token $t$'s KV,
learned from its normalized attention-weighted value error on a logarithmic
scale across profiling reads, and let
$\mathcal S_j(k)$ denote the positions of the $k$ highest-scoring tokens
of message $M_j$. These are the message tokens designated by the sender
for KV recomputation at the reader. A plan $x=(\lambda,\ell)$ specifies
the number of selected repair tokens through fraction $\lambda$ and their inclusive stopping
layer $\ell$, corresponding to a depth of $\ell+1$ layers. It recomputes
\begin{equation}
\begin{split}
P_j(x)&=\mathcal S_j(k)\times\{0,\ldots,\ell\},\\
k&=\lceil\lambda n_j\rceil,\qquad
K_j(x)=(\ell+1)\lceil\lambda n_j\rceil
\end{split}
\label{eq:design-plan}
\end{equation}
cells. The sender fixes this recomputation set before transfer, and the
reader executes it without further token selection.

\sys uses configurable finite grids of token fractions and stopping
depths; the evaluation configuration is specified in
Appendix~\ref{app:eval-prototype}.
The candidate set $\Omega$ contains the configured fraction--depth
combinations and the \rzero and \rtext endpoints. All $\lambda=0$
combinations represent \rzero (complete message-cache reuse).
The combination $(\lambda,\ell)=(1,L-1)$ is \rtext, which recomputes the
full message from token identifiers without transferring its KV.
At each message position designated for KV recomputation, attention
includes all causally visible KV entries, including those reused from the
sender. The effect of repairing a selected set therefore depends on the
still-reused entries it attends to, as well as on the set's positions and
depth. Appendix~\ref{app:design-execution} provides the execution details.

\subsection{A Read-Distortion Contract}\label{sec:design-contract}

\sys measures the representation error that remains where a reader attends
to a message. For a message read $(r,j)$, consider a reference prompt in which every
message follows \rtext. Let $T_{rj}$ contain query positions following the message together with
the final prompt position that predicts the first output token.
For layer $l$, KV head $h$, and message token $t$, let $\bar a_{l,h,t}$ be
reference attention averaged over these queries and over query heads sharing
KV head $h$. Let $V^{\mathrm{fr}}$ denote reference values, and $V^x$ the
values used when this message executes plan $x$, with other messages on
\rtext. Define the read value energy and distortion as
\begin{equation}
\begin{split}
E_{rj}&=\sum_{l,h}\sum_{t\in M_j}\bar a_{l,h,t}
              \|V^{\mathrm{fr}}_{l,h,t}\|_2^2,\\
D_{rj}(x)&=\frac{1}{E_{rj}}
  \sum_{l,h}\sum_{t\in M_j}\bar a_{l,h,t}
  \|V^x_{l,h,t}-V^{\mathrm{fr}}_{l,h,t}\|_2^2.
\end{split}
\label{eq:design-distortion}
\end{equation}
We consider reads with positive reference energy. The denominator is
plan-independent; $D$ is dimensionless and $D(\rtext)=0$. Uniform scaling
of the reference attention cancels between numerator and denominator.
These reference quantities define offline supervision and evaluation;
serving does not compute a fresh reader pass to obtain them.

With attention weights fixed to their reference values,
$E_{rj}D_{rj}(x)$ upper-bounds the sum of squared errors in the message's
contribution to the averaged attention outputs across layers and KV heads
(Appendix~\ref{app:design-analysis}). This bound concerns representation
error and does not directly guarantee end-to-end generation quality.

Let $\hat D_{rj}(x)$ denote the sender's prediction of $D_{rj}(x)$,
estimated as described in Section~\ref{sec:ranking}.
The application specifies two constraints on predicted read distortion.
A per-read cap requires $\hat D_{rj}(x)\le\varepsilon_{\max}$ for every
selected plan; a long-run average constraint requires the mean predicted
distortion across reads to be at most $\bar\varepsilon$, where
$\bar\varepsilon\le\varepsilon_{\max}$. Both thresholds use the
normalization in Equation~\eqref{eq:design-distortion}: they measure error
relative to read value energy, rather than a fraction of full-reuse
distortion.

\subsection{Distortion Predictor}\label{sec:ranking}

To select plans under the read-distortion contract before transfer, the
sender must estimate $D_{rj}(x)$ without fresh reader values or reference
attention weights.
\sys therefore predicts plan distortion from sender decoding statistics
and published context signatures. Token ranking determines which positions
a plan recomputes; a separate predictor estimates the resulting read
distortion.

Let $A_{rj}=D_{rj}(\rzero)$ denote full-reuse distortion, termed the read's
\emph{amplitude}. \sys models the effect of repair as
\begin{equation}
\hat D_{rj}(x)=\hat A_{rj}\,\Phi(x\mid b(n_j)),
\label{eq:design-predictor}
\end{equation}
where $b(n_j)$ is a message-length bucket and $\Phi$ estimates the fraction
of full-reuse distortion remaining after plan $x$, with
$\Phi(\rzero\mid b)=1$ and $\Phi(\rtext\mid b)=0$.
This approximation separates read-specific severity from the response to
repair fraction and depth. Length buckets account for variation in that
response with message length. Sharing the response table reduces online
prediction to one amplitude estimate per read and profile lookups, and
allows candidate plans to be compiled offline.

\paragraph{Ranking once per message.}
\sys uses a gradient-boosted decision-tree regressor to map sender-side
token features $\mathbf f_t$ to a score
$\hat s_t=f_{\mathrm{score}}(\mathbf f_t)$.
Supervision is derived from each token's normalized, attention-weighted
value error under full reuse (Appendix~\ref{app:predictor-preparation}).
The training target averages the logarithm of this contribution over
profiling reads of the same token. A larger score therefore indicates a
larger typical contribution to full-reuse distortion and assigns the
token higher priority for KV recomputation.

The feature vector includes key/value norms averaged within four layer
groups, a hidden-state norm, message-local and relative token positions,
token type, a line-start indicator, and message length. Two attention
statistics measure how strongly the token attends to the sender's
preceding context and how much attention it receives from later message
tokens, capturing context dependence and within-message influence.
Using only sender-local features makes ranking available before transfer
and reusable across readers. The score order defines
$\mathcal S_j(k)$ and is also used to construct the residual profile
$\Phi$. The aggregate $S_j=\sum_{t\in M_j}\exp(\hat s_t)$ supplies
message sensitivity to the amplitude model, connecting token scoring to
both components of the plan-distortion predictor.

\paragraph{Estimating read-specific amplitude.}
Each agent publishes a context signature comprising four vectors of values
averaged over context tokens and layers within each layer group, with KV
heads concatenated. The distance $d(s,r)$ is one minus the
mean cosine similarity between corresponding sender and reader vectors.
The sender estimates amplitude as
\begin{equation}
\hat A_{rj}=\exp g_{\!A}
       \big(\log d(s_j,r),\log S_j,\log n_j\big),
\label{eq:design-amplitude}
\end{equation}
where $g_A$ is a learned log-mean prediction function and distances are
floored at $10^{-6}$ before taking logarithms.
The inputs capture context mismatch, message sensitivity, and message
length, allowing readers with different contexts to receive different
plans despite sharing a token order.

\paragraph{Profiling the repair response.}
\sys constructs $\Phi$ offline using reads with varied messages and sender
and reader contexts. Profiling uses the trained scorer's token order,
matching the token selections used in online repair. For each plan within
a message-length bucket, its entry is the total measured distortion after
repair divided by the total full-reuse distortion over the same reads.
This ratio summarizes the fraction of distortion remaining under that
plan. The fitted profile is constrained to be non-increasing as either
the recomputed token fraction or repair depth increases. Online, the
sender scales this shared profile by the read-specific amplitude estimate
to predict the distortion of each candidate plan. Profiling the executed
repair response captures dependencies on unrepaired cache entries; the
planner does not equate the sum of selected token scores with the
distortion that repair removes.
Appendix~\ref{app:predictor-preparation} provides the training and
profiling procedures.

\subsection{Separable Communication and Repair Cost}\label{sec:costmodel}

Given the predicted distortion of each plan, the sender also estimates
its communication and computation cost. Cache-based plans transfer the
complete message KV and differ in how much they recompute; \rtext
transfers token identifiers and recomputes the entire message.

Let $s^{\mathrm{row}}>0$ be the calibrated time to process one token
through one decoder layer. For sender $s=s_j$ and reader $r$, define the
transfer and placement cost per KV cell as
\begin{equation}
\gamma_{sr}=w_{sr}\frac{b_{\mathrm{cell}}}{\mathrm{BW}_{sr}}
                    +s^{\mathrm{fill}},
\label{eq:design-link}
\end{equation}
where $b_{\mathrm{cell}}$ is the cell size in bytes, $\mathrm{BW}_{sr}$
is link bandwidth in bytes per second, $w_{sr}\in[0,1]$ is the fraction
of transfer time not hidden by overlapping work, and $s^{\mathrm{fill}}$
is the placement time per cell. The plan-dependent time cost is
\begin{equation}
c_{rj}(x)=
\begin{cases}
n_jL\gamma_{sr}+s^{\mathrm{row}}K_j(x),&x\ne\rtext,\\
n_jL s^{\mathrm{row}},&x=\rtext.
\end{cases}
\label{eq:design-cost}
\end{equation}
The cache path pays for transferring all message cells plus the chosen
recomputation; \rtext pays for full message prefill. Common token-identifier
transport and plan-independent prompt work are omitted.

The model assumes additive transfer costs and a constant computation
cost per token--layer unit. The total plan-dependent cost is therefore
$\sum_j c_{rj}(x_{rj})$, providing the separable cost objective used in
subsequent plan selection. If $\gamma_{sr}\ge s^{\mathrm{row}}$,
\rtext can be selected directly: it costs no more than any cache-based
plan and has zero reference distortion.
Deployment enters only through $\gamma_{sr}$, from co-located engines
sharing a page pool to intra-node NVLink and inter-node fabrics;
Section~\ref{sec:eval-systems} reports the bandwidth sweep.
Appendix~\ref{app:cost-details} describes calibration and runtime details.

\subsection{Budget-Constrained Plan Selection}\label{sec:design-optimization}
\label{sec:design-ladders}

Each sender selects plans over successive planning events. Event $k$
assigns reads of message $M_k$, containing $n_k$ cache-bearing tokens, to
a known reader set $R_k$; by default, an event occurs at message
completion. Let $x_{rk}\in\Omega$ be the plan for reader $r$ at event $k$.
An online policy $\Pi$ chooses these plans using the sender's current
information and prior history. The sender minimizes long-run expected
cost per event subject to the predicted-distortion constraints:
\begin{equation}
\begin{aligned}
\min_{\Pi}\quad &
 \limsup_{T\to\infty}\frac1T\sum_{k=1}^{T}
 \mathbb E\!\left[\sum_{r\in R_k}c_{rk}(x_{rk})\right]\\
\text{s.t.}\quad &
 \hat D_{rk}(x_{rk})\le\varepsilon_{\max},\quad r\in R_k,\;k\ge1,\\
&\limsup_{T\to\infty}\frac1T\sum_{k=1}^{T}
 \mathbb E\!\left[\sum_{r\in R_k}
       \big(\hat D_{rk}(x_{rk})-\bar\varepsilon\big)\right]\le0.
\end{aligned}
\label{eq:design-optimization}
\end{equation}
The objective sums communication and computation costs over all readers
of each event. The long-run constraint allocates $\bar\varepsilon$ per
read, so an event with $|R_k|$ readers receives allowance
$|R_k|\bar\varepsilon$. This permits different distortion levels across
reads while the per-read cap limits each individual choice. \rtext
provides a feasible zero-distortion alternative for every read.
Because future messages and reader contexts are unknown, \sys must make
these decisions online while tracking its prior budget usage.

\subsection{Online Budget-Aware Plan Selection}\label{sec:controlplane}

\sys maintains one nonnegative \emph{virtual queue} $Q_k$ per sender,
initialized at $Q_1=0$, to track accumulated deviations from its
predicted-distortion allowance. This scalar state carries budget usage
from earlier events into the current decision. To address
Equation~\eqref{eq:design-optimization} online, \sys uses
\emph{drift-plus-penalty} control~\citep{neely2010stochastic}: each event
balances current time cost against predicted distortion weighted by
$Q_k$. With $W>0$ weighting time cost, this gives the per-read
optimization problem
\begin{equation}
x^*_{rk}\in\mathop{\arg\min}_{x\in\Omega:\hat D_{rk}(x)\le\varepsilon_{\max}}
       \left\{Wc_{rk}(x)+Q_k\hat D_{rk}(x)\right\},
\label{eq:design-priced}
\end{equation}
where a larger $W$ places more weight on time cost relative to the
queue-weighted distortion penalty. Since both terms add across readers,
each reader's plan can be selected separately using the same current
$Q_k$.

\paragraph{Selecting a plan at the current budget state.}
To evaluate Equation~\eqref{eq:design-priced} efficiently, \sys compiles
the residual profile into length-bucket-specific candidate sets called
\emph{repair ladders}. The selector first identifies cache candidates
that satisfy the per-read cap, then searches them using the current
cost--distortion objective. It compares the resulting cache candidate
with \rtext using the full cost, including cache transport. If no cache
candidate is feasible, it selects \rtext. Thus, ladder search implements
the current decision within the budget-control algorithm.
Appendix~\ref{app:design-search} gives the offline construction, search
procedure, and integer-cost approximation.

\paragraph{Updating the budget state.}
After assigning plans to all readers at event $k$, the sender updates
\begin{equation}
Q_{k+1}=\max\!\left\{Q_k+
 \sum_{r\in R_k}\hat D_{rk}(x_{rk})-|R_k|\bar\varepsilon,\;0\right\}.
\label{eq:design-queue}
\end{equation}
Predicted distortion above the event's allowance raises $Q$, increasing
the distortion penalty at subsequent events; an event below the allowance
reduces $Q$, subject to its zero lower bound. All readers in the current
event use the pre-update $Q_k$, followed by one update for that event.
The update is computed locally from the selected plans' predicted
distortions. Algorithm~\ref{alg:design-ladder} combines prediction, plan
selection, budget accounting, and transfer in one online procedure.

\begin{algorithm}[t]
\caption{Online budget-aware plan selection at event $k$}
\label{alg:design-ladder}
\begin{algorithmic}[1]
\REQUIRE $M_k$, $R_k$, shared token order, signatures, links, offline artifacts
\REQUIRE $Q_k$, $W>0$, cap $\varepsilon_{\max}$, budget $\bar\varepsilon$
\FOR{each reader $r\in R_k$}
  \STATE Predict plan distortions and estimate costs.
  \STATE Initialize $x_{rk}\gets\rtext$.
  \STATE Search repair ladders for a cap-feasible cache candidate.
  \IF{a cache candidate is found}
    \STATE Choose $x_{rk}$ between the candidate and \rtext using
           Equation~\eqref{eq:design-priced}.
  \ENDIF
\ENDFOR
\STATE Update $Q$ once using Equation~\eqref{eq:design-queue}.
\STATE Send token IDs, plans, positions for KV recomputation, and
       complete KV pages for cache-based plans.
\end{algorithmic}
\end{algorithm}

The sender transmits token identifiers, the repair fraction and stopping
layer, and the positions designated for KV recomputation; cache-based
plans also include complete message KV pages. The reader executes this
fixed plan as specified in Appendix~\ref{app:design-execution}.

\paragraph{Budget guarantees.}
Every selected plan satisfies the predicted cap. With a positive average
budget, bounded reader counts, and bounded per-read plan-cost range,
total predicted distortion is bounded by the accumulated per-read
allowance plus a constant. Consequently, any excess above the mean
budget vanishes as the read count grows. If predictions equal the
conditional mean of realised distortion given the planner's information
and history, the bound extends to expected cumulative realised
distortion. Appendix~\ref{app:design-analysis} states the assumptions and
proves the budget and cost results.
\space
\section{Evaluation}\label{sec:eval}

We evaluate whether sender-side repair preserves receiver fidelity while
reducing message recomputation, and whether the controller allocates that
work under the predicted-distortion contract. The experiments separate
three questions: the effectiveness of token ranking, the cost of
read-specific allocation, and the runtime conditions under which cache
transport pays. We first report executed outputs on five models. We then
examine budget tracking and its supporting mechanisms, before relating
the saved computation to receiver prefill and communication latency.

\subsection{Experimental Setup}\label{sec:eval-setup}

We evaluate Llama-3.1-8B, Qwen2.5-7B, Qwen3-14B,
Mistral-NeMo-12B, and Qwen3-32B using BF16 eager attention and
batch-one selective prefill on NVIDIA A100, H100, and H200 GPUs.
Thinking is disabled for Qwen3. All models use a shared corpus of
482 tasks from GSM8K, MMLU, MATH, HotpotQA, and GAIA, paired with
436 private contexts.
Model configurations and dataset splits appear in
Appendix~\ref{app:eval-corpus}.

We compare \sys with \rtext, \rzero, and reimplementations of the
selection rules of CacheBlend~\citep{yao2025cacheblend},
EPIC~\citep{hu2025epic}, and RelayCaching~\citep{geng2026relaycaching}
in a common executor. \sysfull is our own fixed-plan variant: it applies
\sys's sender ranking at a fixed fraction and full depth without the
budgeted planner, to isolate ranking from adaptive planning.
The fixed-fraction baselines use $\lambda=0.15$. Random selection,
quarter-depth layer blocks, and shallower fixed-plan variants provide
additional controls. Implementation settings and statistical procedures
are given in Appendix~\ref{app:eval-protocol}.

\subsection{Executed Repair and Receiver Fidelity}\label{sec:eval-outcomes}

\paragraph{End-to-end answer accuracy.}
Table~\ref{tab:eval-benchmark-accuracy} compares the accuracy of generated
answers for Qwen3-32B across benchmark sources and methods. Accuracy is
the fraction marked correct by each dataset's checker. All methods use
the same 593 held-out receiver prompts over 80 tasks.

\sys achieves pooled accuracy of 69.1\% at budget 0.2, compared with
69.3\% for \rtext. The paired task-cluster difference is $-0.2$ percentage points
\ci{-2.0}{1.6}. Tightening the budget to 0.1 gives 69.3\%, with a
difference of $0.0$ points \ci{-1.2}{1.3}. Both configurations satisfy
the five-point non-inferiority criterion
(Appendix~\ref{app:eval-protocol}), and both also meet the stricter
three-point margin used by the debate pilot in
Figure~\ref{fig:teaser}. This conclusion concerns pooled
accuracy; individual benchmarks can move in different directions.
Results for the other four models are reported in
Appendix~\ref{app:eval-outcome-details}.

\begin{table}[t]
\centering\scriptsize
\setlength{\tabcolsep}{2pt}
\caption{Qwen3-32B checker accuracy (\%) on 593 held-out receiver
prompts; \sys uses the 300\,GB/s link preset.}
\label{tab:eval-benchmark-accuracy}
\begin{tabular}{@{}lrrrrrr@{}}
\toprule
Method & GSM8K & MMLU & MATH & HotpotQA & GAIA & Pooled \\
\midrule
\rtext & 96.3 & 42.6 & 63.7 & 82.3 & 38.6 & 69.3 \\
EPIC & 97.5 & 48.9 & 66.7 & 80.8 & 29.8 & 70.5 \\
CacheBlend & 97.5 & 45.4 & 66.7 & 82.3 & 31.6 & 70.2 \\
RelayCaching & 96.3 & 46.8 & 71.6 & 82.3 & 35.1 & 71.3 \\
\sysfull & 96.9 & 44.7 & 66.7 & 82.3 & 35.1 & 70.2 \\
\sys ($\bar\varepsilon=0.2$) & 95.7 & 45.4 & 61.8 & 81.5 & 36.8 & 69.1 \\
\sys ($\bar\varepsilon=0.1$) & 96.9 & 43.3 & 61.8 & 82.3 & 38.6 & 69.3 \\
\bottomrule
\end{tabular}
\space
\end{table}

\begin{figure*}[t]
\centering
\includegraphics[width=\textwidth]{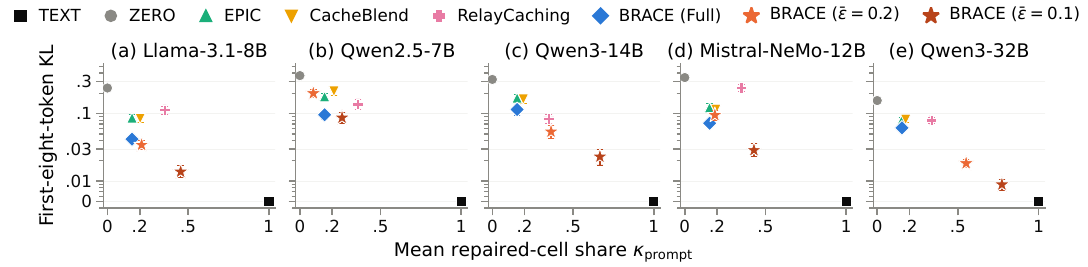}
\caption{Receiver KL$_8$ across five models: at fixed repair,
sender ranking reduces KL$_8$ by 1.3--2.2\xx against EPIC and CacheBlend.}
\label{fig:eval-outcomes}
\end{figure*}

\paragraph{Sender ranking improves a fixed repair budget.}
Figure~\ref{fig:eval-outcomes} compares output fidelity with repair work.
KL$_8$ is the teacher-forced KL divergence averaged over the first eight
tokens of the \rtext continuation. The repair fraction
$\kappa_{\rm prompt}$ averages the proportion of message KV cells
recomputed per receiver prompt. \sysfull reduces KL$_8$
relative to EPIC and CacheBlend by 1.4--2.2\xx on the four exploratory
models, using equal or fewer repaired cells. The reduction is 1.3\xx
on Qwen3-32B. On Llama-3.1-8B, for example, \sysfull yields KL$_8$
0.042, compared with 0.087 for EPIC and 0.085 for CacheBlend.
CacheBlend recomputes 0.203 of message cells, versus 0.153 for
\sysfull, before separately accounting for its detection work.
The ranking benefit also appears in whole-continuation KL and token
argmax agreement, the fraction of positions with the same highest-probability
token as \rtext (Appendix~\ref{app:eval-outcome-details}). Thus, the sender's
statistics identify useful repair positions without a receiver-side probe.

\paragraph{The budget selects an operating point.}
Tightening the budget from 0.2 to 0.1 reduces KL$_8$ on every model.
On Llama-3.1-8B it falls from 0.034 to 0.014 as
$\kappa_{\rm prompt}$ increases from 0.212 to 0.454. On Qwen3-14B,
it falls from 0.054 to 0.023 as the repair fraction increases from
0.364 to 0.667. These means include the \rtext exit: respectively
13\% and 51\% of Qwen3-14B prompts use \rtext at the two budgets.
The exit contributes both zero distortion and full recomputation.

An equal numerical budget has different implications across models.
At budget 0.2, Qwen2.5-7B recomputes only 0.083 of message cells on
the mean prompt, while Qwen3-32B recomputes 0.551. Amplitude and the
repair response determine this difference; $\bar\varepsilon$ is an
absolute normalized-distortion allowance, rather than a fixed fraction
of each model's full-reuse distortion. Consequently, the primary
contrast against \sysfull is not a matched-work comparison. \sys
has lower KL$_8$ on Llama-3.1-8B and both Qwen3 models, but higher KL$_8$ on
Qwen2.5-7B and Mistral-NeMo-12B at budget 0.2. Its contribution is the budgeted
allocation and text/cache choice, rather than a universal divergence
improvement over its own fixed ranked plan.

\paragraph{Output stability and accuracy measure different effects.}
Table~\ref{tab:eval-quality} reports answer change. It compares extracted
answers with \rtext; responses reaching the 512-token cap or lacking an
extractable answer share one outcome class. Full reuse changes 18.0--42.1\% of answers on
the exploratory models and 18.7\% on Qwen3-32B; \sys at budget 0.1
lowers the rate on every model.
Qwen2.5-7B remains relatively insensitive at the answer level: its
cache-based methods change 31--37\% of answers despite substantial
differences in KL$_8$.

\begin{table}[t]
\centering\scriptsize
\setlength{\tabcolsep}{2pt}
\caption{Answer change from \rtext (\%) across five models.}
\label{tab:eval-quality}
\begin{tabular}{@{}lrrrrr@{}}
\toprule
Method & \shortstack{Llama-3.1\\8B} & \shortstack{Qwen2.5\\7B} & \shortstack{Qwen3\\14B} & \shortstack{Mistral-\\NeMo-12B} & \shortstack{Qwen3\\32B} \\
\midrule
\rtext & 0.0 & 0.0 & 0.0 & 0.0 & 0.0 \\
\rzero & 36.6 & 34.9 & 18.0 & 42.1 & 18.7 \\
EPIC & 28.0 & 34.1 & 14.9 & 32.9 & 17.0 \\
CacheBlend & 26.7 & 37.4 & 14.8 & 31.9 & 16.9 \\
RelayCaching & 26.3 & 31.5 & 11.7 & 35.2 & 14.7 \\
\sysfull & 23.5 & 33.9 & 12.9 & 26.3 & 13.0 \\
\sys ($\bar\varepsilon=0.2$) & 23.5 & 33.6 & 10.2 & 27.2 & 8.9 \\
\sys ($\bar\varepsilon=0.1$) & 16.4 & 31.4 & 5.5 & 18.3 & 5.7 \\
\bottomrule
\end{tabular}
\space
\end{table}

Accuracy and output stability need not move together. At budget 0.1,
\sys matches \rtext's 69.3\% accuracy on Qwen3-32B while reducing
answer change from 18.7\% under full reuse to 5.7\%. Preserved
accuracy does not by itself imply closer preservation of the reference
behavior. We report accuracy alongside divergence and answer change;
Appendix~\ref{app:eval-answers} provides the per-benchmark analysis and
capped-answer sensitivity.

\subsection{Budget Tracking and Calibration}\label{sec:eval-contract}

\begin{figure}[t]
\centering
\includegraphics[width=.49\columnwidth]{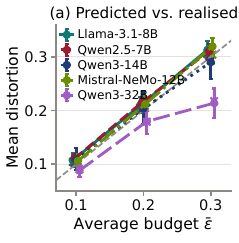}\hfill
\includegraphics[width=.49\columnwidth]{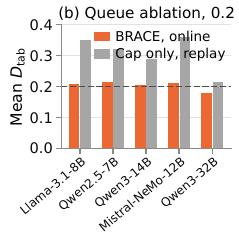}
\caption{Predicted-distortion budget tracking and queue ablation across
five models.}
\label{fig:eval-contract}
\end{figure}

Figure~\ref{fig:eval-contract} separates the queue's allocation effect
from prediction error. We use a predicted cap of 0.35 and average
budgets of 0.1, 0.2, and 0.3. Here $D_{\rm tab}$ denotes the stored
distortion response for a selected plan; $D_{\rm exec}$ denotes distortion
measured when the chosen plans execute jointly.
At budget 0.2, online mean predictions are 0.18--0.21 against
table-realised means of 0.18--0.22 (Figure~\ref{fig:eval-contract}(a)).
The first four models track the requested operating region, with a
finite-stream excess; Qwen3-32B uses less than its allowance. Across all three budgets, the
largest positive relative excess in $D_{\rm tab}$ is 10.3\% online
and 8.4\% in continuous replay. These are empirical lookup results,
not measurements of a realised hard cap.

The queue matters even though every decision already obeys the predicted
cap. Removing it leaves replay mean distortion at 0.22--0.36, independent
of the requested average budget (Figure~\ref{fig:eval-contract}(b)). The cap-only rule chooses the cheapest individually
feasible plan and has no reason to compensate for expensive reads with
additional repair elsewhere. The virtual queue supplies that incentive:
spending above the accumulated allowance raises the subsequent distortion
price. Its online maximum at budget 0.2 is 0.68--1.71 across the five
models (Appendix~\ref{app:eval-contract-details}).

Aggregate agreement does not imply conditional calibration. Selected-plan
$\sum D_{\rm tab}/\sum\hat D$ ranges from 0.98 to 1.08 across budgets
and models, but errors within prediction bins are larger. At budget
0.2, 8.5--17.4\% of online segments exceed 0.35 in table-realised
distortion, although their predictions obey the cap. For single-message
prompts alone, the corresponding rates are 7.0--13.2\%.
The queue uses predicted distortion and therefore cannot correct
systematic errors in the predictor. Its realised-distortion guarantee
requires the additional calibration assumptions in
Appendix~\ref{app:design-analysis}. A conformal adjustment, inflating
each prediction by a held-out quantile of its residual, would bound the
realised exceedance rate without distributional assumptions; we leave
this calibration layer to future work.

The controller groups queue updates by receiver prompt within a stream,
rather than by sender message completion as in
Section~\ref{sec:controlplane}. Moreover, jointly repairing two messages
can change their responses relative to isolated lookup. At budget 0.2,
executed summed distortion exceeds lookup by more than 25\% on
0--8.2\% of eligible two-message prompts on the first four models and
24.4\% on Qwen3-32B. We retain these distinctions when interpreting
the replayed cost results below.

\subsection{Why Sender-Side Repair Works}\label{sec:eval-mechanisms}

\begin{figure}[t]
\centering
\includegraphics[width=.49\columnwidth]{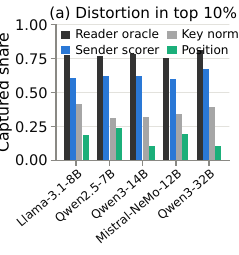}\hfill
\includegraphics[width=.49\columnwidth]{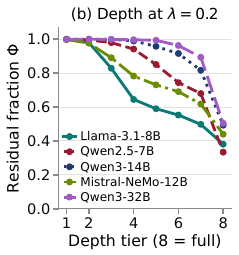}
\caption{Sender ranking captures 60--68\% of full-reuse distortion in
the top 10\% of tokens; repair depth determines the residual.}
\label{fig:eval-profile}
\end{figure}

\paragraph{A small token set carries much of the error.}
Figure~\ref{fig:eval-profile}(a) measures how much full-reuse distortion
is associated with the selected tokens. A reader-specific oracle's top
10\% accounts for 75--81\% of the distortion mass. The sender scorer
captures 60--68\%, versus 31--42\% for key norm and 11--24\% for
position. This concentration explains why ranking matters at small
fractions: a random selection spends most of its work on cells that
contribute little to the read-weighted error.

\paragraph{Depth determines whether those tokens are repaired.}
Figure~\ref{fig:eval-profile}(b) shows that, at $\lambda=0.2$,
full-depth residual fractions
$\Phi=\sum D/\sum A$ are 0.381, 0.334, 0.493, 0.440, and 0.504.
Half-depth repair instead leaves 0.645, 0.942, 0.990, 0.783, and
0.997. The layer distribution explains this difference. The first
eighth of depth contributes at most 0.1\% of pooled amplitude on every
model, and the deepest layers carry a large share of it. Shallow repair
cannot remove error in layers whose KV remains stale. Llama offers useful intermediate stopping
points; the Qwen models require much deeper repair. The controller's
choices reflect this structure: partial-depth cache plans account for
22.4\% of Llama decisions and 27.7\% of Mistral decisions at budget
0.3, but none on either Qwen3 model.

\paragraph{Ranking and response transfer across the tested shifts.}
True token-distortion orders for two readers of the same message have
mean Spearman correlation 0.960--0.990. One sender order is therefore
useful to multiple readers in this corpus. Scorer correlations with true
token distortion remain 0.75--0.81 on held-out contexts, tasks, and
message types. Pooled profile-transfer log error is at most 0.014,
although per-read variation is larger. Message length and token position
are major scorer features on four models; this evidence supports the
complete sender-feature scorer, rather than attributing its benefit
solely to attention-derived content statistics.

Amplitude prediction is less precise, with $\rho(\hat A,A)=0.24$--0.63
and mean absolute log error 0.14--0.25, and is the main remaining
prediction error (Appendix~\ref{app:eval-prediction}). Distortion is
also more reliable for ordering plans within a prompt than for
predicting output divergence across prompts: the median within-prompt
Spearman correlation between $D_{\rm exec}$ and KL$_8$ is 0.73--0.92,
whereas pooled correlations are 0.16--0.54. We accordingly interpret $D$
as a representation-error budget with useful plan ordering rather than
as an answer-quality predictor.

\subsection{Allocation Cost at Matched Distortion}\label{sec:eval-allocation}

We compare adaptive allocation with the lower convex hull of 34 fixed
plans: 32 fraction--depth combinations, \rzero, and \rtext. A hull
point represents a read-independent randomized mixture of two fixed
plans. It knows their realised aggregate responses in hindsight and has
no individual predicted cap. We interpolate its cost at \sys's achieved
mean $D_{\rm tab}$, rather than compare nominal budgets.

\begin{figure}[t]
\centering
\includegraphics[width=.6\columnwidth]{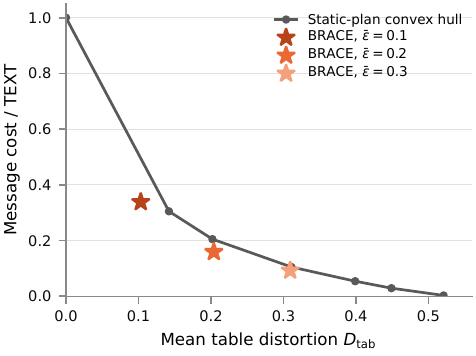}
\caption{Llama-3.1-8B matched-distortion message cost: at budget 0.1,
\sys saves 15.6 percentage points of \rtext cost against fixed plans.}
\label{fig:eval-cost-links}
\end{figure}

Figure~\ref{fig:eval-cost-links} reports the available full-corpus
replay. On the four exploratory models at budgets 0.1 and 0.2,
\sys costs 0.68--0.93 of the static mixture under the 300\,GB/s
preset. Read-specific allocation exploits differences in message length
and predicted amplitude: the same fractional repair costs more on a long
message, and removes different absolute distortion on different reads.
On Llama-3.1-8B at budget 0.1, the difference is 15.6 percentage points of
\rtext's message cost. A large relative reduction need not imply a large
absolute one; on Qwen2.5-7B at budget 0.3, the difference is only
about 0.7 percentage points of \rtext cost.

\subsection{Prefill Work and Communication}\label{sec:eval-systems}

\paragraph{Saved message cells translate into fewer receiver queries.}
Private-prompt positions still execute at every layer. On the online
corpus, \rzero removes 31--40\% of the mean prompt's query rows and
\sys at budget 0.2 removes 12--34\%; on uncontended physical repair
executions, its paired prefill-time ratios to \rtext range from 0.75
to 0.90 (denominators, hardware, and aggregate work in
Appendix~\ref{app:eval-accounting}).

\begin{figure}[t]
\centering
\includegraphics[width=.49\columnwidth]{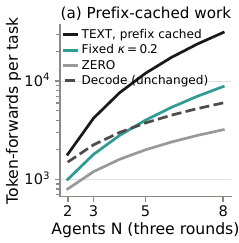}\hfill
\includegraphics[width=.49\columnwidth]{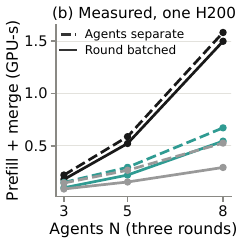}
\caption{Three-round debate prefill work and H200 time: fixed 20\%
repair cuts prefill-plus-merge time by 2.8\xx at eight agents.}
\label{fig:eval-system}
\end{figure}

To expose the workload dependence, we count prefill token-forwards in
an all-to-all debate while increasing the number of agents $N$: three
rounds, 400 private tokens per agent, and 250-token messages. The
baseline is prefix-cached \rtext, in which each agent reuses its own
history and prefills only newly received peer messages; repair at
fraction $\kappa$ prefills that share of each message.
Fixed $\kappa=0.2$ reduces prefill token-forwards by 57\%, 67\%, and
72\% at $N=3,5,8$ (Figure~\ref{fig:eval-system}(a)). The saving grows
with scale because each round adds $(N-1)$ peer messages per agent
while the private context stays fixed, so messages dominate the
remaining prefill work. These are counts of layerwise token
computations, not attention FLOPs or elapsed time.

The independent execution microbenchmark in
Figure~\ref{fig:eval-system}(b) measures the associated prefill and merge
cost. With eight agents batched by round, \rtext costs 1.50 GPU-s
per task, compared with 0.54 for fixed $\kappa=0.2$ and 0.29 for
\rzero: reductions of 2.8\xx and 5.1\xx. A short prefill still pays
for processing the model weights and attending over the existing cache,
which explains why elapsed time does not scale with token counts alone.

\paragraph{The link determines whether the saving pays for transport.}
The design compares complete-cache transport and repair with \rtext.
Under Equation~\eqref{eq:design-cost}, \rtext dominates all cache
plans when $\gamma_{sr}\ge s^{\rm row}$.

\begin{figure}[t]
\centering
\includegraphics[width=.7\columnwidth]{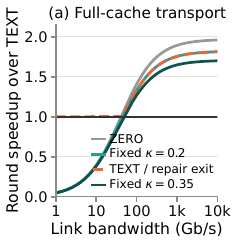}
\caption{Complete-cache transport sensitivity: fixed 20\% repair
crosses \rtext near 44.8\,Gb/s on H200.}
\label{fig:eval-communication}
\end{figure}

Figure~\ref{fig:eval-communication} illustrates this effect for a
Llama receiver of two 250-token messages, combining measured H200
prefill and merge with modelled complete-cache transfer. Repair at
$\kappa=0.2$ roughly halves the compute, but shipping the complete
KV payload overtakes \rtext below a crossover near 44.8\,Gb/s;
above it the speedup grows toward 1.79\xx. Cache transport
therefore pays off on datacenter links and loses on slower ones.
Complete-page placement has not been separately remeasured.

\subsection{Goodput in a Loaded Prefill Pool}\label{sec:eval-serving}

Figure~\ref{fig:eval-serving} reports TTFT-SLO goodput for
Llama-3.1-8B on a CUDA-graph prefill pool with GPU-to-GPU cache
transfer. At 15.3 offered requests/s,
the first sweep level where prefix-cached \rtext misses the TTFT SLO on
at least 10\% of requests, \sys delivers 15.0 versus 12.1 good
requests/s, a 1.24\xx gain. At 18.7 offered requests/s, it delivers
18.0 versus 9.1 good requests/s (1.99\xx), while p95 TTFT falls
from 341 to 117\,ms. Across the sweep, peak goodput rises from
12.1 to 20.9 requests/s (1.73\xx); the two peaks occur at different
offered loads. The SLO and trace protocol appear in
Appendix~\ref{app:eval-serving}.

The cache arm executes 31\% as many query rows as \rtext, reducing
mean service time from 45.3 to 32.8\,ms, including prediction and
KV transfer. A same-GPU A100 run shows the same gain
(Appendix~\ref{app:eval-serving}). These results
show that \sys turns saved prefill work into higher serving capacity
and fewer TTFT-SLO violations.

\space
\section{Conclusion}\label{sec:conclusion}

In order to free the servers from unnecessary re-prefilling to increase system throughput, in this paper we presented \sys, which combines a read-level distortion model,
sender-side token ranking, and online cost-aware selection of text or
selectively repaired KV. Its controller enforces per-read
predicted-distortion caps and bounds long-run average predicted
distortion. Across the evaluated models, selective repair improves output
fidelity over full reuse while reducing receiver prefill work. In a
loaded A100 prefill pool, \sys raises peak TTFT-SLO goodput by 1.73\xx
over prefix-cached text. These results support distortion-budgeted
cross-context KV reuse for multi-agent serving.
\space

\section*{Acknowledgements}
This work was supported by a collaboration program between university and Amazon.

\bibliography{references}
\bibliographystyle{mlsys2025}

\clearpage
\appendix
\section{Selective Prefill Execution}\label{app:design-execution}
\label{sec:appendix}

This appendix specifies how the reader executes the sender-assigned repair
plans defined in Section~\ref{sec:design-plans}.

\paragraph{Layerwise execution.}
The reader allocates KV buffers covering all positions of its assembled
prompt at every decoder layer. It places each received message's
sender-produced KV vectors in the corresponding prompt positions and
re-encodes the positional information in the keys for those positions.
This changes positional alignment, while the cached representations
remain conditioned on the sender's context. Let $B_r$ denote the positions
processed through all $L$ decoder layers: the reader's own prompt tokens,
all tokens of messages received as \rtext, and any message tokens without
sender KV entries. The last category includes a final generated token
that has not yet been processed by the sender's decoder.

For a chosen plan $x_{rj}=(\lambda_{rj},\ell_{rj})$, write
$k_{rj}=\lceil\lambda_{rj}n_j\rceil$. The reader maps the message-local
positions $\mathcal S_j(k_{rj})$ to its assembled prompt; denote the
resulting prompt positions by $\mathcal S_{rj}$. For \rzero, set
$\ell_{rj}=-1$ and $\mathcal S_{rj}=\varnothing$. Let $U_l$ be the positions
at which the reader evaluates decoder layer $l$. The following union
ranges over messages received with KV caches:
\begin{equation}
U_l=B_r\;\cup\!\bigcup_{j:\ell_{rj}\ge l}\mathcal S_{rj}.
\label{eq:design-queries}
\end{equation}
For every position in $U_l$, the reader computes query, key, and value
vectors from that position's input hidden state, writes the computed KV
vectors into its layer-$l$ buffers, and evaluates the decoder layer's
attention and feedforward operations. Attention uses the full KV buffers
under the usual causal mask: a query can attend to all prompt positions
up to and including its own position, whether their KV vectors were
recomputed or reused. Restricting $U_l$ therefore reduces the positions
at which decoder computations execute, without removing unmodified
message tokens from the attention context.

For every prompt position $t\in\mathcal S_{rj}$, the reader executes
decoder layers $0,\ldots,\ell_{rj}$ for token $t$ and replaces its KV vectors
at those layers.
At layers $l>\ell_{rj}$, it performs no query, KV, or hidden-state computation
for that token; the KV buffers retain the sender-produced vectors for the
same token at each such layer. Message tokens outside
$\mathcal S_{rj}$ retain their sender-produced KV vectors at every layer.

\paragraph{Reference computation and prompt completion.}
KV recomputation does not generally reproduce the fresh reference values.
At layer $l>0$, a token's input hidden state incorporates attention
computations from preceding layers, which may have used reused KV vectors
at other positions. That hidden state, and consequently the recomputed
KV vectors, can differ from the result of fully prefilling the reader's
prompt. If every prompt position is instead processed at every layer,
the executor performs the same mathematical computation as standard full
prefill; this provides its correctness reference.

In our prompt construction, template tokens following the message spans
also belong to $B_r$. The final prompt token is therefore processed through
all $L$ layers, producing the final hidden state required to predict the
first output token.

\paragraph{Context publication and on-demand reads.}
Context signatures are published when contexts change, independently of
individual read requests. The default planning event assumes readers are
known when the message completes. For an on-demand memory read, the cache
holder performs a separate planning event for the requested readers,
using the latest available signatures. No realised-distortion measurement
is returned to the sender for budget accounting. Retention for future
requests belongs to the surrounding cache service.

\section{Distortion Predictor Preparation}\label{app:predictor-preparation}

This appendix specifies the training and profiling procedures supporting
Section~\ref{sec:ranking}. Table~\ref{tab:design-artifacts} summarizes the
offline artifacts provisioned to online serving.

\paragraph{Ranking tokens once.}
For message token $t$ in read $(r,j)$, define its read-weighted stale
deviation and normalized contribution by
\begin{equation}
\begin{split}
\delta_{rj,t}&=\sum_{l,h}\bar a_{l,h,t}
 \|V^{\mathrm{st}}_{l,h,t}-V^{\mathrm{fr}}_{l,h,t}\|_2^2,\\
\widetilde\delta_{rj,t}&=\delta_{rj,t}/E_{rj},
\end{split}
\label{eq:design-token-deviation}
\end{equation}
where $V^{\mathrm{st}}$ denotes the sender-produced values. Thus
$A_{rj}=\sum_{t\in M_j}\widetilde\delta_{rj,t}$.
The training procedure averages the logarithm of
$\widetilde\delta_{rj,t}$ over profiling reads of the same message token,
clipping contributions at $10^{-12}$ before taking logarithms. The
read-specific normalizer $E_{rj}$ does not change token ordering within
a read. A gradient-boosted scorer fits these targets using only sender
features: key/value norms averaged within the four layer groups, the input
hidden-state norm at the first stopping layer, message length, absolute and
relative token position, token type, and a line-start indicator. Attention
received from later message tokens (influence) and attention assigned to
the sender's private context prefix (contamination) provide two additional
features.
The score $\hat s_t$ predicts this reader-averaged log target, rather than
the deviation measured for an individual reader. One ordering therefore serves
every reader of a message. Its exponentiated sum
$S_j=\sum_{t\in M_j}\exp(\hat s_t)$ supplies an aggregate sensitivity
feature to the amplitude regressor.

\paragraph{Estimating read amplitude.}
Each context signature comprises four mean-value vectors, averaging context
tokens and layers within each depth group and concatenating KV heads. Let
$z_a^{(g)}$ denote group $g$ for agent $a$. For sender $s$ and reader $r$,
their context distance is
\begin{equation}
d(s,r)=1-\frac14\sum_{g=1}^4
               \cos(z_s^{(g)},z_r^{(g)}),
\label{eq:design-distance}
\end{equation}
In Equation~\eqref{eq:design-amplitude}, $g_A$ is the learned log-mean
prediction function, including any
offline calibration. Distances are floored at
$10^{-6}$ before taking logarithms. The gradient-boosted amplitude
regressor uses Gamma loss with a log link and is constrained to be
non-decreasing in distance, targeting mean amplitude rather than the geometric
mean of a log-transformed target. Message sensitivity and context distance
can therefore affect amplitude separately. Four value summaries require
8\,KiB in FP16 for Llama-3.1-8B; a signature is refreshed independently of
individual reads. A published signature can differ from the reader's context at execution
time; this mismatch is a source of prediction error.

\paragraph{Measuring the repair response.}
\sys measures the read distortion remaining after selective recomputation
to capture the effects of dependencies between recomputed and reused KV.
The per-read profiling procedure uses message--sender-context--reader-context
triples,
covering varied message sources, lengths, and context compositions. Context
pools vary instructions, documents, tools, and history; predictor inputs
exclude identities, roles, topology positions, and task labels. The
fitting procedure freezes the scorer before collecting its repair profile
and reserves disjoint sources and context pools for calibration and validation.
This makes the artifacts model-level rather than application-specific;
accuracy on new traffic remains an empirical property.

For each profiling read, other prompt material follows the reference path.
\rtext supplies reference attention and values,
and \rzero supplies amplitude and per-layer baseline terms. The executor
then evaluates each nonzero fraction $\lambda$ by recomputing the
top-ranked $\lceil\lambda n_j\rceil$ message tokens through all $L$
layers, recording the contribution $D_l$ of each layer to $D$.
Because a decoder layer's message values depend only on recomputation at
that layer and preceding layers, each plan stopping at $\ell$ can be
evaluated from these full-depth measurements:
\begin{equation}
D(\lambda,\ell)=
 \sum_{l\le\ell}D_l(\lambda,L-1)
 +\sum_{l>\ell}D_l(\rzero).
\label{eq:design-slicing}
\end{equation}
For $l\le\ell$, the plan stopping at $\ell$ and the full-depth plan
recompute the same message positions and produce identical layer-$l$
message values. For $l>\ell$, the plan stopping at $\ell$ uses the original
sender-produced message values, giving the corresponding \rzero
distortion terms. Reference attention weights and energy are unchanged
across these evaluations. One full-depth executor run per fraction
therefore supplies distortion measurements for all configured stopping depths.

Within each length bucket, the raw profile is the sum of measured
distortions under plan $x$ divided by the sum of full-reuse amplitudes
over the same profiling reads with positive full-reuse amplitude.
Amplitude-weighted monotone
smoothing makes the predictor non-increasing in fraction and depth;
intermediate fractions use linear interpolation. Monotonicity is a fitted
structure, not a claim about every execution. Validation must assess the
complete prediction pipeline on held-out traffic, including calibration
after policy selection.

\begin{table}[t]
\caption{Offline artifacts used before reader prefill. The scorer ranks
tokens; only the amplitude and profile predict read distortion.}
\label{tab:design-artifacts}
\centering\small
\setlength{\tabcolsep}{3pt}
\begin{tabular}{@{}>{\raggedright\arraybackslash}p{.25\columnwidth}>{\raggedright\arraybackslash}p{.37\columnwidth}>{\raggedright\arraybackslash}p{.30\columnwidth}@{}}
\toprule
Artifact & Online input & Output / purpose\\
\midrule
Token scorer & Sender token statistics & Shared repair order\\
Amplitude model & Context distance, aggregate score, length & Read amplitude $\hat A$\\
Residual profile & Plan, length bucket & Residual fraction $\Phi$\\
Cost constants & Plan, link state & Read-cost estimate\\
Suffix ladders & Length bucket, cap, price & Repair candidate\\
\bottomrule
\end{tabular}
\end{table}

\section{Cost Model Details}\label{app:cost-details}

\paragraph{Cache payload and placement.}
A KV cell contains keys and values for all $H$ KV heads, each of dimension
$d_h$. At 16-bit precision, its size is $b_{\mathrm{cell}}=4Hd_h$ bytes.
Cache-based plans transfer complete message cache pages, including cells
that the reader will overwrite. This avoids per-plan page gathering and
gives all cache-based plans for a read the same transfer cost.
The placement constant $s^{\mathrm{fill}}$ includes both cache placement
and positional-key re-encoding.

\paragraph{Calibration and cost accounting.}
The computation constant $s^{\mathrm{row}}$, placement constant
$s^{\mathrm{fill}}$, link bandwidth, and non-overlapped transfer fraction
must be calibrated for the target runtime. The additive model assumes
that the time for processing a token at a layer is independent of which
other positions are processed. Actual time to first token can combine
overlapping transfers by a maximum; kernel tiling and shared-link
contention can also couple costs. Equation~\eqref{eq:design-cost} is the
additive planning objective rather than an exact expression for those
execution schedules. Token identifiers travel on both paths, and
plan-independent prompt work is omitted from the objective. End-to-end
measurements must additionally account for sender instrumentation and
scoring overhead.

\section{Repair-Ladder Search}\label{app:design-search}

This appendix describes the search subroutine used within the online
algorithm in Section~\ref{sec:controlplane}. For a generic read $(r,j)$
at event $k$, write $\eta=Q_k/W$. Dividing the per-read objective in
Equation~\eqref{eq:design-priced} by $W$ gives
$c_{rj}(x)+\eta\hat D_{rj}(x)$.
For cache-based plans, temporarily
replace $\lceil\lambda n_j\rceil$ by $\lambda n_j$ and define the normalized
repair volume $q(x)=\lambda(\ell+1)/L$, the fraction of message cells
recomputed without integer rounding. For $b=b(n_j)$, subtracting the common cache-transfer cost and dividing
by $n_jLs^{\mathrm{row}}$ gives the normalized objective
\begin{equation}
q(x)+\pi_{rj}\Phi(x\mid b),\qquad
\pi_{rj}=\frac{\eta\hat A_{rj}}{n_jLs^{\mathrm{row}}},
\label{eq:design-price}
\end{equation}
with feasible residual $\Phi(x\mid b)\le t_{rj}$, where
$t_{rj}=\varepsilon_{\max}/\hat A_{rj}$. If $\hat A_{rj}=0$, all predicted
distortions vanish and the sender chooses the minimum-cost path.

For each length bucket, offline construction represents cache-based plans as
points $(q(x),\Phi(x\mid b))$. A plan is dominated if another plan uses no
more recomputation and predicts no more distortion, with at least one
strict improvement; such plans are removed. Write $p_1,\ldots,p_m$ for
the remaining frontier plans, ordered by increasing repair volume and
decreasing residual.
A cap admits exactly the frontier points $p_i,\ldots,p_m$, where $p_i$ is
the first point with $\Phi(p_i\mid b)\le t_{rj}$.
\sys stores the lower convex hull of \emph{each} such suffix as a
\emph{ladder}; each retained vertex represents a repair plan, called a
\emph{rung}. A single unconstrained hull is insufficient: a tight cap
can make a plan excluded from that hull the minimum-cost feasible plan.
Building all suffix ladders costs $O(m^2)$ offline.

For rung $u$, let $(q_u,\Phi_u)$ denote its repair volume and residual
profile value. The consecutive step slopes
\begin{equation}
\sigma_u=\frac{\Phi_u-\Phi_{u+1}}{q_{u+1}-q_u}
\label{eq:design-slopes}
\end{equation}
decrease with repair volume. Replacing rung $u$ by $u+1$ changes the
normalized objective by
$(q_{u+1}-q_u)(1-\pi_{rj}\sigma_u)$. This change improves or preserves
the objective when $\pi_{rj}\sigma_u\ge1$.
The sender performs one binary search to identify the feasible frontier
suffix, followed by another to locate the minimizing plan on that suffix's
ladder. It compares the candidate's full objective, including transport,
with the objective of \rtext. At zero price, the candidate is the
minimum-cost plan on the feasible ladder. The two searches take $O(\log m)$
time and exactly minimize the per-read objective in Equation~\eqref{eq:design-priced} under the
normalized affine cost model (Appendix~\ref{app:design-analysis}).

The executor uses integer token counts. Rounding adds fewer than
$\ell+1$ token--layer computations for a given plan but can change
frontier and hull membership.
The prototype re-evaluates ladder rungs at integer costs, approximating
the full integer-grid optimum. Two-search exactness applies to the
normalized model; the cap and final \rtext comparison remain enforced
in either mode.
\space
\section{Analysis of the \sys Decision Rule}\label{app:design-analysis}

\paragraph{Fixed-weight value-error bound.}
Fix a layer and KV head, and abbreviate the averaged reference weights by
$a_t=\bar a_{l,h,t}$. The message's contribution is
$o^M=\sum_{t\in M_j}a_tV_t$. Since
$\mu=\sum_{t\in M_j}a_t\le1$, weighted Cauchy--Schwarz gives
\begin{equation}
\begin{split}
\left\|\sum_t a_t(V_t^x-V_t^{\mathrm{fr}})\right\|_2^2
 &\le \mu\sum_ta_t\|V_t^x-V_t^{\mathrm{fr}}\|_2^2\\
 &\le\sum_ta_t\|V_t^x-V_t^{\mathrm{fr}}\|_2^2.
\end{split}
\end{equation}
Summing over layers and heads yields
$\sum_{l,h}\|o^{M,x}_{l,h}-o^{M,\mathrm{fr}}_{l,h}\|_2^2
\le E_{rj}D_{rj}(x)$. This statement uses the same averaged reference
weights for both contributions; it does not compare the actual attention
weights or establish relative error with respect to $\|o^M\|_2^2$.

Reused keys can change attention weights, and subsequent decoder layers
can amplify or suppress the resulting perturbations. The bound therefore
does not establish a bound on answer accuracy or full-model output
divergence. The definition of $D_{rj}(x)$ also isolates one message's
repair while other messages follow \rtext. Summing these isolated read
distortions provides budget accounting, but does not establish an error
bound for a prompt containing several simultaneously reused messages.

\paragraph{Causal slicing.}
Consider two executions with the same message-token positions designated
for KV recomputation, the same plans for
all other prompt material, and identical reference weights and energy.
One repairs message cells through $\ell$; the other repairs them through
$L-1$. The executions coincide through layer $\ell$, by induction on the
decoder's layer dependencies. At layers $l>\ell$, the execution stopping
at $\ell$ uses
the original stale message values. Its value-error terms there equal the
corresponding \rzero terms, irrespective of changes to other tokens'
hidden states. These two observations give
Equation~\eqref{eq:design-slicing}. They do not assert equality of later
hidden states or generated outputs.

\paragraph{Exactness of cap-conditioned ladders.}
For the construction in Appendix~\ref{app:design-search}, fix a read
$(r,j)$ and its length bucket. Write $\pi=\pi_{rj}$ and
$t=t_{rj}$, and suppress the bucket argument of $\Phi$. Use normalized
costs $q(x)=\lambda(\ell+1)/L$. A dominated cache point cannot improve either feasibility under
$\Phi\le t$ or the objective $q+\pi\Phi$. The feasible frontier points
therefore form a suffix. A linear objective attains a minimum over this
finite set at a vertex of its lower convex hull. Along that hull, slopes
$\sigma_u$ decrease, and successive objective differences are
$(q_{u+1}-q_u)(1-\pi\sigma_u)$. Their signs change at most once, so a
binary search finds a minimizing vertex. The first search identifies the
suffix; the second searches its slopes. Ties may be broken toward greater
repair without changing the objective. Direct comparison with \rtext
completes the minimization because \rtext is the only remaining action.
If no cache point meets the cap, \rtext is selected directly.

Ceiling token counts change $q$ and can change hull membership. Scanning
the old hull at rounded costs does not extend the exactness result to
the integer grid. Reconstructing the frontier from exact costs, or
evaluating the full finite action set, would be needed for that claim.

\paragraph{Deterministic predicted-budget bound.}
Assume $Q_1=0$, $|R_k|\le R_{\max}$, finite
$0<\bar\varepsilon\le\varepsilon_{\max}$, and
$\max_xc_{rk}(x)-\min_xc_{rk}(x)\le c^{\mathrm{rng}}$.
Let $N_T=\sum_{k\le T}|R_k|$ count the reads planned through event $T$.
The queue and predicted mean satisfy
\begin{equation}
Q_k\le Q_{\max}:=
 \frac{Wc^{\mathrm{rng}}}{\bar\varepsilon}
       +R_{\max}\varepsilon_{\max},
\label{eq:design-backlog}
\end{equation}
and, for $N_T>0$,
\begin{equation}
\frac{\sum_{k\le T}\sum_{r\in R_k}\hat D_{rk}(x_{rk})}{N_T}
 \le\bar\varepsilon+\frac{Q_{\max}}{N_T}.
\label{eq:design-budget}
\end{equation}
The cap bounds each chosen predicted distortion. Moreover, the final
comparison with \rtext ensures
\begin{equation}
Wc_{rk}(x_{rk})+Q_k\hat D_{rk}(x_{rk})
 \le Wc_{rk}(\rtext).
\label{eq:design-text-comparison}
\end{equation}
When $Q_k>Wc^{\mathrm{rng}}/\bar\varepsilon$, a choice with
$\hat D_{rk}(x_{rk})\ge\bar\varepsilon$ would violate
Equation~\eqref{eq:design-text-comparison}. Hence all reads have
$\hat D_{rk}(x_{rk})<\bar\varepsilon$ above this threshold, and the queue cannot
increase there. Below the threshold, a single increase is at most
$R_{\max}\varepsilon_{\max}$. This proves
Equation~\eqref{eq:design-backlog}, including for approximate candidate
selection that retains the cap and \rtext comparison.

The queue update also implies
$Q_{k+1}\ge Q_k+\sum_{r\in R_k}\hat D_{rk}(x_{rk})
-|R_k|\bar\varepsilon$.
Summation yields
\begin{equation}
\sum_{k\le T}\sum_{r\in R_k}\hat D_{rk}(x_{rk})
 \le\bar\varepsilon N_T+Q_{T+1}.
\end{equation}
The deterministic bound follows upon substituting $Q_{\max}$ and dividing
by $N_T$. With finitely many senders, summing their cumulative inequalities
gives a system-wide bound with their summed backlog constants; its
transient vanishes as total reads grow.

\paragraph{Cap-only selection and decentralized budgets.}
If $\bar\varepsilon=\varepsilon_{\max}$, every chosen plan has
$\hat D_{rk}\le\bar\varepsilon$, so the queue remains zero. The normalized
planner then minimizes each read's cost subject only to its predicted
cap. At a fixed positive queue value, larger amplitudes and shorter
messages increase the normalized price in
Equation~\eqref{eq:design-price}, tending to favor more repair.
For a finite sender population, applying the same budget at each sender
is sufficient for the system-wide asymptotic mean budget, but restricts
allocation relative to using one global distortion price.

\paragraph{Conditional calibration and realised distortion.}
Let $\mathcal F_k$ contain all decision-time information and prior
history used by the planner at event $k$.
A sufficient condition for the factored predictor assumes $A_{rk}>0$
almost surely and, for every candidate $x$, requires
\begin{equation}
\begin{split}
\mathbb E[A_{rk}\mid\mathcal F_k]&=\hat A_{rk},\\
\mathbb E[D_{rk}(x)/A_{rk}\mid A_{rk},\mathcal F_k]
 &=\Phi(x\mid b(n_k)).
\end{split}
\label{eq:design-calibration}
\end{equation}
The tower property then gives
$\mathbb E[D_{rk}(x)\mid\mathcal F_k]=\hat D_{rk}(x)$.
Since the selected action is measurable from $\mathcal F_k$, the equality
also holds for that action. Taking expectations of the cumulative
predicted-budget inequality gives
\begin{equation}
\mathbb E\!\left[\sum_{k\le T}\sum_{r\in R_k}D_{rk}(x_{rk})\right]
 \le\bar\varepsilon\mathbb E[N_T]+Q_{\max}.
\end{equation}
This is a bound on expected cumulative distortion relative to expected
read count, not an almost-sure realised cap or a bound on the expectation
of a random finite-horizon ratio. Unconditional calibration of a profile
or amplitude separately does not imply Equation~\eqref{eq:design-calibration}.
Validation must address action selection and the deployment distribution.

\paragraph{Cost comparison under exogenous events.}
For this result, use the exact normalized planner. For the vector of
plans $\boldsymbol{x}_k=(x_{rk})_{r\in R_k}$, define total event cost and
predicted distortion by
\begin{equation}
\begin{split}
c_k(\boldsymbol{x}_k)&=\sum_{r\in R_k}c_{rk}(x_{rk}),\\
\hat D_k(\boldsymbol{x}_k)&=\sum_{r\in R_k}\hat D_{rk}(x_{rk}).
\end{split}
\end{equation}
Write $c_k$ and $\hat D_k$ for their values at the chosen plans. The planner
minimizes $Wc_k+Q_k\hat D_k$. Assume planning events (message lengths,
predicted amplitudes, link states, and reader sets) are independent and
identically distributed and
unaffected by past actions. Let $c^{\mathrm{opt}}$ be the
infimum average cost per planning event among causal policies using the
same sender-side information and finite action set, subject to the same
predicted cap and mean budget.
Under these assumptions, stationary randomized policies achieve or
arbitrarily approach that infimum in the expected cost--distortion region.
For $y_k=\hat D_k-|R_k|\bar\varepsilon$, the queue update gives
\begin{equation}
\tfrac12(Q_{k+1}^2-Q_k^2)\le\mathcal B+Q_ky_k,
\qquad \mathcal B=\tfrac12(R_{\max}\varepsilon_{\max})^2,
\end{equation}
because $|y_k|\le R_{\max}\varepsilon_{\max}$. Compare the selected
action with a feasible stationary randomized policy, independent of $Q_k$.
Its expected budget increment is nonpositive; exact per-event
minimization therefore bounds expected drift plus cost by
$\mathcal B+Wc^{\mathrm{opt}}$, up to an arbitrarily small comparator gap.
Summing, using $Q_1=0$ and nonnegative terminal Lyapunov function, then
dividing by $WT$, gives
\begin{equation}
\limsup_{T\to\infty}\frac1T\sum_{k\le T}\mathbb E[c_k]
 \le c^{\mathrm{opt}}+\frac{\mathcal B}{W}.
\end{equation}
The argument is the drift-plus-penalty comparison of
\citet{neely2010stochastic}. It applies to the specified exogenous-event
model; feedback through agent-generated future messages and the integer
candidate approximation require separate cost analyses.
\space
\section{Evaluation Protocol and Populations}\label{app:eval-protocol}

\makeatletter
\setlength{\@fptop}{0pt}
\setlength{\@fpsep}{12pt}
\setlength{\@fpbot}{0pt plus 1fil}
\setlength{\@dblfptop}{0pt}
\setlength{\@dblfpsep}{12pt}
\setlength{\@dblfpbot}{0pt plus 1fil}
\makeatother
\setcounter{topnumber}{3}
\setcounter{dbltopnumber}{3}
\setcounter{totalnumber}{4}
\renewcommand{\topfraction}{0.9}
\renewcommand{\dbltopfraction}{0.9}
\renewcommand{\textfraction}{0.07}
\renewcommand{\floatpagefraction}{0.8}
\renewcommand{\dblfloatpagefraction}{0.8}

This appendix specifies the populations, execution conventions, and
statistical procedures behind Section~\ref{sec:eval}. Subsequent sections
separate generated outcomes, controller diagnostics, repair mechanisms,
prediction, runtime accounting, and pilot studies. Experiment identifiers beginning \texttt{LADDER}
refer to \sys; this identifier is retained only in the accompanying data.

\newsavebox{\evalsupportbox}
\newlength{\evalsupportmax}
\newcommand{\evalsupporttable}[3]{%
  \sbox{\evalsupportbox}{\footnotesize\setlength{\tabcolsep}{3pt}%
    #1}%
  \setlength{\evalsupportmax}{1.2\columnwidth}%
  \ifdim\wd\evalsupportbox>\evalsupportmax
    \begin{table*}[t]
    \centering\footnotesize
    \caption{#2}\label{#3}
    \ifdim\wd\evalsupportbox>\textwidth
      \resizebox{\textwidth}{!}{\usebox{\evalsupportbox}}%
    \else\usebox{\evalsupportbox}\fi
    \end{table*}%
  \else
    \begin{table}[t]
    \centering\footnotesize
    \caption{#2}\label{#3}
    \ifdim\wd\evalsupportbox>\columnwidth
      \resizebox{\columnwidth}{!}{\usebox{\evalsupportbox}}%
    \else\usebox{\evalsupportbox}\fi
    \end{table}%
  \fi}

\subsection{Prototype Configuration}\label{app:eval-prototype}

The quality campaign uses BF16 eager attention and batch-one selective
prefill. We profile eight depth tiers and scorer-ranked fractions
$\{0.05,0.10,0.20,0.30\}$, plus \rzero and \rtext. These fractions
and depth tiers instantiate the configurable plan grid defined in
Section~\ref{sec:design-plans}. The predicted cap is
$\varepsilon_{\max}=0.35$, with average budgets
$\bar\varepsilon\in\{0.1,0.2,0.3\}$. Generated outputs are available
at 0.1 and 0.2; results at 0.3 concern distortion and cost only.

\subsection{Records, Validation, and Execution Aliases}

A design read is a message--reader pair. An experimental
\texttt{read\_id} identifies a receiver prompt, which can contain two
segments and hence two design reads. Contract statistics weight segments
equally; generated outcomes and timing statistics weight receiver prompts.
The published plots use $\kappa_{\rm prompt}$ for the mean per-prompt
repaired-cell fraction, called \texttt{cells\_frac} or
$\kappa_{\rm read}$ in the original analysis. We use this explicit
prompt notation to preserve the design's meaning of a read.

For $P$ receiver prompts, with $K_i$ repaired message cells and $n_i$
reusable tokens in prompt $i$, the two repair summaries are
\begin{equation}
\kappa_{\rm prompt}=\frac{1}{P}\sum_i\frac{K_i}{n_iL},\qquad
\kappa_{\rm agg}=\frac{\sum_iK_i}{L\sum_i n_i}.
\end{equation}
The former weights prompts equally; the latter measures aggregate
message-cell work. Neither includes unchanged private-prompt computation.
Predicted distortion is denoted $\hat D$, stored plan response
$D_{\rm tab}$, and jointly executed distortion $D_{\rm exec}$.
Lookup and execution agree for a single-message prompt. For two-message
prompts, stored responses use uniform plans, whereas the controller can
assign different plans to the two segments; lookup is then a surrogate.

We merge resumed parts, exclude smoke-tagged runs and runs with a failed
validation gate, and retain the last record for a duplicated
(prompt identifier, segment). Execution records additionally retain
method identity. The manifest contains a small number of repeated
entries, approximately 0.3\%; deduplication precedes aggregation.
Validation checks include all-row selective prefill against ordinary
prefill, reference-energy consistency, and direct depth-composition
checks. A warning about multi-message composition is distinct from a
failed executor gate; its interaction measurements are reported in
Appendix~\ref{app:eval-mechanism-details}.

Different policy configurations can select the same physical execution.
For example, a \sys decision can resolve to \rtext or coincide with
another budget's repair plan. For a method's output mean, we associate
the physical result with every policy it serves, retaining exactly one
observation per prompt and policy. This includes its text exits.
For pooled plan correlations, timing fits, and physical-execution
summaries, we count the execution once. Aliases are not additional
independent measurements. In particular, excluding text aliases from a
policy's fidelity mean would remove its exact-reference decisions and
change the population being evaluated.

\subsection{Uncertainty and Prespecified Comparisons}

Each task-cluster bootstrap samples the task identifiers with replacement,
retaining every prompt or segment belonging to a sampled task. The
estimator is recomputed on the resulting rows, so tasks with more reads
retain their contribution to a per-read mean. We use 2,000 draws from
\texttt{numpy.random.default\_rng(0)} and report the 2.5th and 97.5th
percentiles. Paired comparisons resample per-prompt differences within
the same draw. For a paired time ratio, both numerator and denominator
use the same prompts.

The two-way sensitivity independently resamples task identifiers and
receiver-context identifiers. A row receives the product of its task's
and context's resampling multiplicities, and the weighted difference is
normalized by the total weight. This is a pigeonhole bootstrap over the
observed sparse task--context incidence matrix. Its wider intervals
reflect dependence shared through either factor; it does not create
unobserved task--context combinations.

The answer-class rule, task-cluster bootstrap, and convex-mixture
comparator were fixed before the later exploratory model outcomes.
Other claim wording and analyses followed inspection of those four
models. Qwen3-32B was run after those rules were fixed; because part of
its profile stage had already been observed, we do not describe the
five-model analysis as preregistered.

Accuracy comparisons use a 5-percentage-point margin. Under the stored
checker rule, non-inferiority requires the lower one-sided 95\% bound
of the paired difference to exceed $-5$ points; equivalence additionally
requires the upper bound below $+5$ points. These are the two-sided
90\% percentile bounds used in the report. A 95\% interval crossing
zero alone establishes neither conclusion. Typical pooled intervals have
roughly four-point half-widths, varying by model and method. A formal
power analysis is not available; the intervals should not be interpreted
as excluding arbitrarily small losses. Dataset-level comparisons are
exploratory. The report applies Holm correction within each model's
35 comparisons (seven methods by five datasets); other displayed
intervals are pointwise. No test compares answer change with \rtext's
structurally zero self-change.

\subsection{Baseline and Cost Conventions}

The common executor holds model weights, prompts, and generation settings
fixed across selection rules. EPIC selects a leading message prefix.
CacheBlend uses a receiver-side layer-1 value-deviation check before
full-depth repair. RelayCaching includes detection and a hidden-state
relay schedule, fixed at $L/8,L/4,3L/8$ across models in this campaign.
\sysfull, our fixed-plan variant, selects the sender's top-ranked tokens
at fraction 0.15 and recomputes them through full depth; it shares the
token scorer with \sys and omits the budgeted planner. Random and LayerBlock have
representation and teacher-forced divergence results, but no generated
answer results in the principal campaign. These controls are not
reproductions of complete serving systems. A tuned fraction sweep,
model-specific RelayCaching schedule, and KVCOMM execution are outside
the available evidence.

Repaired-message cells, total executed query rows, and transport bytes
are separate accounts. Detection rows are not included in a method's
repaired-cell fraction; total query rows capture their execution cost.
RelayCaching additionally communicates hidden states. For the design's
message cost, every cache-based segment pays its complete KV payload
plus its chosen repair; a text segment pays full message prefill.
A mixed text/cache prompt must therefore be priced per segment. The
reported matched-distortion comparison uses the replay's summed message
costs, with a common \rtext denominator. Whole-prefill affine terms
and unchanged private context are not part of this ratio.

The transport model uses bytes per second; bandwidth axes use bits per
second. A 300\,GB/s link is 2,400\,Gb/s. Complete-cache costs are charged
per receiver, with no multicast discount. The report's link prices
use the recorded exposed-transfer and placement constants. System
microbenchmark projections below explicitly assume additive transfer
with no overlap; they are not measurements of distributed execution.

\section{Corpus and Model Coverage}\label{app:eval-corpus}

The shared corpus contains 120 GSM8K, 120 MMLU, 80 MATH, 120 HotpotQA,
and 42 GAIA tasks. Of its 436 contexts, 349 contexts and 386 tasks form
the training pool, with 87 contexts and 96 tasks held out. The online subset retains
80 held-out tasks. Message generation and receiver evaluation use the
same source tasks across models, while tokenization changes message
length and bucket membership.

\begin{table*}[t]
\centering\small
\setlength{\tabcolsep}{5pt}
\caption{Models and retained online populations. $b_{\rm cell}$ includes
both keys and values in BF16. Amplitude $A=D(\rzero)$ and median message
length $n$ are measured on the profile split; message share is the mean
fraction of receiver-prompt tokens belonging to reusable messages there.
Qwen3-32B was run after the analysis rules had been fixed on the other
four models.}
\label{tab:eval-traffic}
\begin{tabular}{@{}lrrrrr@{}}
\toprule
Model & $L/H_{\rm KV}/b_{\rm cell}$ (KiB) & $A$: median / p90 & Median $n$ & Message share (\%) & Prompts \\
\midrule
Llama-3.1-8B & 32 / 8 / 4 & 0.499 / 0.64 & 245 & 41 & 596 \\
Qwen2.5-7B & 28 / 4 / 2 & 0.325 / 0.46 & 204 & 37 & 596 \\
Qwen3-14B & 40 / 8 / 4 & 0.493 / 0.78 & 183 & 36 & 596 \\
Mistral-NeMo-12B & 40 / 8 / 4 & 0.381 / 0.54 & 217 & 37 & 596 \\
Qwen3-32B & 64 / 8 / 4 & 0.623 / 1.34 & 214 & 39 & 593 \\
\bottomrule
\end{tabular}
\space
\end{table*}

\evalsupporttable{\begin{tabular}{@{}lrrrr@{}}
\toprule
Model & Amplitude prompts & Profile prompts / segments & Holdout: context / task / type & Online messages / tasks / contexts \\
\midrule
Llama-3.1-8B & 14,959 & 2,996 / 3,808 & 495 / 498 / 499 & 250 / 80 / 87 \\
Qwen2.5-7B & 14,956 & 2,996 / 3,808 & 495 / 498 / 499 & 250 / 80 / 87 \\
Qwen3-14B & 14,935 & 2,990 / 3,799 & 495 / 498 / 499 & 250 / 80 / 87 \\
Mistral-NeMo-12B & 14,938 & 2,993 / 3,805 & 495 / 498 / 499 & 250 / 80 / 87 \\
Qwen3-32B & 14,941 & 2,996 / 3,808 & 495 / 498 / 499 & 249 / 80 / 87 \\
\bottomrule
\end{tabular}
}{Retained stage populations. Holdout columns
count prompts; the profile column distinguishes prompts from segments.
Online message/task/context counts refer to the generated-outcome
population. The first four models have 596 online prompts and 751
segments; Qwen3-32B has 593 and 748.}{tab:eval-corpus-counts}

The nominal manifests contain 15,000 amplitude prompts, 3,000 profile
prompts, 1,500 holdout prompts, and 600 online prompts. A few records
are dropped for tokenization or context-window constraints; retained
counts appear in Table~\ref{tab:eval-corpus-counts}. All five models
have 495, 498, and 499 prompts in the context, task, and message-type
holdouts. Their combined segment count is 1,921 per model. The
profile splits contain 1,266--1,269 messages, typically with about
three readers per message. Two-message prompts account for 155 online
prompts per model.

Observed training message-type shares are approximately 49\% solutions,
21\% critiques, and 15\% each summaries and plans. These are the
retained shares, rather than the nominal sampling weights. Online
segments comprise about 50\% solutions, 17\% critiques, 15\%
summaries, 10\% plans, and 8\% verification.

\evalsupporttable{\begin{tabular}{@{}lrrrrrrr@{}}
\toprule
Model & GSM8K & MMLU & MATH & HotpotQA & GAIA & Sender cut (\%) & TEXT cap / unanswered (\%) \\
\midrule
Llama-3.1-8B & 76 & 44 & 60 & 60 & 10 & 3.5 & 12.8 / 13.6 \\
Qwen2.5-7B & 41 & 53 & 62 & 52 & 7 & 1.3 & 5.5 / 5.9 \\
Qwen3-14B & 94 & 58 & 93 & 69 & 10 & 0.4 & 6.4 / 6.4 \\
Mistral-NeMo-12B & 82 & 43 & 68 & 59 & 12 & 0.0 & 2.5 / 2.7 \\
Qwen3-32B & 98 & 52 & 93 & 67 & 14 & 0.7 & 8.1 / 8.3 \\
\bottomrule
\end{tabular}
}{Sender checker accuracy by source dataset
(percent, profile messages), retained sender truncation, and online
\rtext cap-hit/unanswered rates. Sender generation is capped at 1,536
tokens; receiver generation at 512. Sender messages reaching the cap
remain in the corpus. Unanswered includes cap hits and missing extracted
answers, so its rate can exceed the cap-hit rate.}{tab:eval-sender}

Length buckets are $[0,96)$, $[96,192)$, $[192,384)$,
$[384,768)$, and $[768,\infty)$ tokens. For Llama, the five profile
buckets contain 153, 1,012, 1,921, 543, and 179 segments. The median
message lengths across the five models are 245, 204, 183, 217, and
214 tokens. Profile message share averages 0.36--0.41, but varies
substantially across tasks. On online HotpotQA prompts it is only
0.09--0.16, leaving much of the prefill outside the cache-bearing spans.
Online MATH and GAIA have substantially larger shares. The full
length, dataset, and message-type accounts are supplied in the
accompanying numerical tables.

Distortion budgets are model-relative under the design's normalization.
Profile amplitude medians are 0.499, 0.325, 0.493, 0.381, and 0.623;
98.5\%, 38.6\%, 92.8\%, 63.1\%, and 99.6\% of segments,
respectively, have $A>0.35$. Thus, the same predicted cap makes full
reuse feasible on many more Qwen2.5-7B reads than Qwen3 reads.
Amplitude is not bounded by one: Qwen3-32B's p90 is 1.34. Comparing
models at a common numerical budget therefore requires their amplitude,
realised distortion, and repair work together.

\section{Generated Outcomes and Robustness}\label{app:eval-outcome-details}

\subsection{Complete Operating-Point Statistics}

Table~\ref{tab:eval-accuracy-other-models} reports absolute benchmark
accuracies for Llama-3.1-8B, Qwen2.5-7B, Qwen3-14B, and
Mistral-NeMo-12B. The Qwen3-32B comparison appears in
Table~\ref{tab:eval-benchmark-accuracy} in the main text.

\evalsupporttable{\begin{tabular}{@{}llrrrrrrr@{}}
\toprule
Model & Method & GSM8K & MMLU & MATH & HotpotQA & GAIA & Pooled & $\Delta$ vs TEXT [95\% CI] \\
\midrule
Llama-3.1-8B & \rtext & 65.0 & 41.7 & 45.1 & 57.7 & 15.8 & 49.7 & --- \\
 & \rzero & 70.6 & 41.7 & 39.2 & 54.6 & 17.5 & 49.7 & +0.0 [-4.1, +4.1] \\
 & EPIC & 70.6 & 39.6 & 43.1 & 56.9 & 15.8 & 50.2 & +0.5 [-2.1, +2.9] \\
 & CacheBlend & 68.7 & 43.1 & 42.2 & 56.9 & 15.8 & 50.3 & +0.7 [-2.2, +3.5] \\
 & RelayCaching & 68.1 & 39.6 & 41.2 & 59.2 & 15.8 & 49.7 & +0.0 [-3.4, +3.3] \\
 & \sysfull & 67.5 & 43.1 & 41.2 & 57.7 & 17.5 & 50.2 & +0.5 [-1.9, +2.8] \\
 & \sys ($\bar\varepsilon=0.2$) & 65.6 & 42.4 & 44.1 & 53.1 & 14.0 & 48.7 & -1.0 [-3.2, +1.3] \\
 & \sys ($\bar\varepsilon=0.1$) & 68.7 & 43.1 & 39.2 & 55.4 & 14.0 & 49.3 & -0.3 [-2.6, +1.8] \\
\midrule
Qwen2.5-7B & \rtext & 17.2 & 51.4 & 29.4 & 70.8 & 26.3 & 40.1 & --- \\
 & \rzero & 19.6 & 50.0 & 30.4 & 66.2 & 17.5 & 38.8 & -1.3 [-4.7, +1.8] \\
 & EPIC & 17.2 & 49.3 & 30.4 & 67.7 & 14.0 & 37.9 & -2.2 [-5.5, +1.0] \\
 & CacheBlend & 18.4 & 51.4 & 31.4 & 69.2 & 17.5 & 39.6 & -0.5 [-3.7, +2.6] \\
 & RelayCaching & 19.0 & 52.8 & 26.5 & 65.4 & 26.3 & 39.3 & -0.8 [-3.7, +2.0] \\
 & \sysfull & 17.2 & 52.1 & 28.4 & 65.4 & 24.6 & 38.8 & -1.3 [-4.6, +1.8] \\
 & \sys ($\bar\varepsilon=0.2$) & 19.0 & 52.8 & 30.4 & 66.9 & 22.8 & 39.9 & -0.2 [-3.5, +2.9] \\
 & \sys ($\bar\varepsilon=0.1$) & 17.8 & 54.2 & 29.4 & 70.8 & 28.1 & 41.1 & +1.0 [-1.7, +3.6] \\
\midrule
Qwen3-14B & \rtext & 93.3 & 51.4 & 67.6 & 83.8 & 29.8 & 70.6 & --- \\
 & \rzero & 96.9 & 63.2 & 67.6 & 85.4 & 29.8 & 74.8 & +4.2 [+1.1, +7.4] \\
 & EPIC & 96.9 & 56.2 & 68.6 & 85.4 & 28.1 & 73.2 & +2.5 [-0.4, +5.6] \\
 & CacheBlend & 94.5 & 54.2 & 70.6 & 84.6 & 29.8 & 72.3 & +1.7 [-0.8, +4.4] \\
 & RelayCaching & 95.1 & 52.8 & 63.7 & 82.3 & 24.6 & 70.0 & -0.7 [-2.9, +1.4] \\
 & \sysfull & 95.1 & 54.2 & 69.6 & 82.3 & 28.1 & 71.6 & +1.0 [-0.9, +3.3] \\
 & \sys ($\bar\varepsilon=0.2$) & 94.5 & 53.5 & 67.6 & 84.6 & 29.8 & 71.6 & +1.0 [-0.6, +2.8] \\
 & \sys ($\bar\varepsilon=0.1$) & 94.5 & 52.1 & 67.6 & 84.6 & 28.1 & 71.1 & +0.5 [-1.0, +2.0] \\
\midrule
Mistral-NeMo-12B & \rtext & 66.3 & 37.5 & 35.3 & 73.8 & 33.3 & 52.5 & --- \\
 & \rzero & 62.0 & 57.6 & 39.2 & 76.2 & 21.1 & 56.2 & +3.7 [-1.7, +9.8] \\
 & EPIC & 64.4 & 49.3 & 41.2 & 73.1 & 26.3 & 55.0 & +2.5 [-2.0, +7.4] \\
 & CacheBlend & 65.6 & 46.5 & 40.2 & 74.6 & 29.8 & 55.2 & +2.7 [-0.7, +6.2] \\
 & RelayCaching & 63.2 & 54.2 & 41.2 & 74.6 & 22.8 & 55.9 & +3.4 [-1.6, +8.4] \\
 & \sysfull & 64.4 & 42.4 & 41.2 & 73.8 & 31.6 & 54.0 & +1.5 [-2.1, +5.1] \\
 & \sys ($\bar\varepsilon=0.2$) & 65.6 & 47.9 & 38.2 & 72.3 & 22.8 & 54.0 & +1.5 [-2.7, +5.7] \\
 & \sys ($\bar\varepsilon=0.1$) & 67.5 & 37.5 & 37.3 & 74.6 & 29.8 & 53.0 & +0.5 [-1.7, +2.9] \\
\bottomrule
\end{tabular}
}{Answer accuracy (\%)
for the other four models, with the same stored-checker convention as
Table~\ref{tab:eval-benchmark-accuracy}. Each model uses 596 receiver
prompts over 80 tasks. Dataset populations are 163 GSM8K, 144 MMLU,
102 MATH, 130 HotpotQA, and 57 GAIA prompts. The final column reports
the pooled paired difference from \rtext in percentage points with a
task-cluster 95\% interval. Differences are computed before rounding.
\sys uses the 300\,GB/s link preset and includes text exits.}{tab:eval-accuracy-other-models}

Tables~\ref{tab:eval-full-l8}--\ref{tab:eval-full-q32} report the
principal generated operating points. Change and unanswered rates are
percentages. KL$_8$ and change include every policy's text exits and
shared executions. The checker column follows the stored dataset
checker: it is absolute accuracy for \rtext and a paired
percentage-point difference for other methods. It is distinct from the
answer-class rule; the conservative sensitivity follows below.
All intervals are task-cluster 95\% intervals over 80 tasks and
596 prompts per model, or 593 on Qwen3-32B.

\evalsupporttable{\begin{tabular}{@{}lrrrrr@{}}
\toprule
Method & $\kappa_{\rm prompt}$ & KL$_8$ [95\% CI] & Change [95\% CI] & $U$ & Checker $\Delta$ (pp) \\
\midrule
\rtext & 1.000 & 0.000 [0.000, 0.000] & 0.0 [0.0, 0.0] & 13.6 & 49.7 \\
\rzero & 0.000 & 0.240 [0.218, 0.262] & 36.6 [30.8, 42.8] & 12.4 & +0.0 [-4.1, +4.1] \\
EPIC & 0.153 & 0.087 [0.078, 0.097] & 28.0 [22.6, 33.8] & 10.1 & +0.5 [-2.1, +2.9] \\
CacheBlend & 0.203 & 0.085 [0.075, 0.095] & 26.7 [21.9, 32.0] & 11.4 & +0.7 [-2.2, +3.5] \\
RelayCaching & 0.355 & 0.113 [0.098, 0.128] & 26.3 [21.6, 31.2] & 12.2 & +0.0 [-3.4, +3.3] \\
\sysfull & 0.153 & 0.042 [0.036, 0.048] & 23.5 [18.7, 28.4] & 11.4 & +0.5 [-1.9, +2.8] \\
\sys ($\bar\varepsilon=0.2$) & 0.212 & 0.034 [0.030, 0.040] & 23.5 [18.4, 28.7] & 10.9 & -1.0 [-3.2, +1.3] \\
\sys ($\bar\varepsilon=0.1$) & 0.454 & 0.014 [0.011, 0.017] & 16.4 [12.6, 20.8] & 11.7 & -0.3 [-2.6, +1.8] \\
\bottomrule
\end{tabular}
}{Llama-3.1-8B generated outcomes.
$U$ is the unanswered percentage; checker accuracy on \rtext is absolute,
with other rows expressed relative to it.}{tab:eval-full-l8}
\evalsupporttable{\begin{tabular}{@{}lrrrrr@{}}
\toprule
Method & $\kappa_{\rm prompt}$ & KL$_8$ [95\% CI] & Change [95\% CI] & $U$ & Checker $\Delta$ (pp) \\
\midrule
\rtext & 1.000 & 0.000 [0.000, 0.000] & 0.0 [0.0, 0.0] & 5.9 & 40.1 \\
\rzero & 0.000 & 0.366 [0.319, 0.412] & 34.9 [29.0, 40.6] & 4.0 & -1.3 [-4.7, +1.8] \\
EPIC & 0.153 & 0.180 [0.159, 0.202] & 34.1 [28.3, 39.8] & 3.7 & -2.2 [-5.5, +1.0] \\
CacheBlend & 0.211 & 0.215 [0.187, 0.246] & 37.4 [31.4, 43.0] & 2.9 & -0.5 [-3.7, +2.6] \\
RelayCaching & 0.359 & 0.138 [0.116, 0.160] & 31.5 [25.5, 37.1] & 4.4 & -0.8 [-3.7, +2.0] \\
\sysfull & 0.153 & 0.096 [0.083, 0.112] & 33.9 [28.1, 39.2] & 4.4 & -1.3 [-4.6, +1.8] \\
\sys ($\bar\varepsilon=0.2$) & 0.083 & 0.200 [0.172, 0.226] & 33.6 [27.9, 38.7] & 5.0 & -0.2 [-3.5, +2.9] \\
\sys ($\bar\varepsilon=0.1$) & 0.261 & 0.087 [0.071, 0.104] & 31.4 [25.7, 37.1] & 4.4 & +1.0 [-1.7, +3.6] \\
\bottomrule
\end{tabular}
}{Qwen2.5-7B generated outcomes,
with the same definitions as Table~\ref{tab:eval-full-l8}.}{tab:eval-full-q7}
\evalsupporttable{\begin{tabular}{@{}lrrrrr@{}}
\toprule
Method & $\kappa_{\rm prompt}$ & KL$_8$ [95\% CI] & Change [95\% CI] & $U$ & Checker $\Delta$ (pp) \\
\midrule
\rtext & 1.000 & 0.000 [0.000, 0.000] & 0.0 [0.0, 0.0] & 6.4 & 70.6 \\
\rzero & 0.000 & 0.321 [0.281, 0.361] & 18.0 [13.7, 22.6] & 3.9 & +4.2 [+1.1, +7.4] \\
EPIC & 0.153 & 0.171 [0.150, 0.193] & 14.9 [10.8, 19.6] & 4.2 & +2.5 [-0.4, +5.6] \\
CacheBlend & 0.192 & 0.164 [0.141, 0.186] & 14.8 [11.0, 18.8] & 3.9 & +1.7 [-0.8, +4.4] \\
RelayCaching & 0.350 & 0.084 [0.071, 0.097] & 11.7 [8.2, 15.7] & 6.0 & -0.7 [-2.9, +1.4] \\
\sysfull & 0.153 & 0.115 [0.095, 0.138] & 12.9 [9.3, 16.8] & 3.7 & +1.0 [-0.9, +3.3] \\
\sys ($\bar\varepsilon=0.2$) & 0.364 & 0.054 [0.043, 0.067] & 10.2 [7.3, 13.4] & 5.2 & +1.0 [-0.6, +2.8] \\
\sys ($\bar\varepsilon=0.1$) & 0.667 & 0.023 [0.017, 0.029] & 5.5 [3.4, 8.1] & 5.4 & +0.5 [-1.0, +2.0] \\
\bottomrule
\end{tabular}
}{Qwen3-14B generated outcomes,
with the same definitions as Table~\ref{tab:eval-full-l8}.}{tab:eval-full-q14}
\evalsupporttable{\begin{tabular}{@{}lrrrrr@{}}
\toprule
Method & $\kappa_{\rm prompt}$ & KL$_8$ [95\% CI] & Change [95\% CI] & $U$ & Checker $\Delta$ (pp) \\
\midrule
\rtext & 1.000 & 0.000 [0.000, 0.000] & 0.0 [0.0, 0.0] & 2.7 & 52.5 \\
\rzero & 0.000 & 0.342 [0.307, 0.379] & 42.1 [35.7, 48.5] & 2.7 & +3.7 [-1.7, +9.8] \\
EPIC & 0.154 & 0.123 [0.108, 0.140] & 32.9 [27.8, 38.4] & 2.9 & +2.5 [-2.0, +7.4] \\
CacheBlend & 0.192 & 0.115 [0.101, 0.129] & 31.9 [26.1, 37.6] & 2.3 & +2.7 [-0.7, +6.2] \\
RelayCaching & 0.351 & 0.240 [0.211, 0.271] & 35.2 [28.8, 41.3] & 2.9 & +3.4 [-1.6, +8.4] \\
\sysfull & 0.154 & 0.072 [0.062, 0.083] & 26.3 [22.0, 31.5] & 2.3 & +1.5 [-2.1, +5.1] \\
\sys ($\bar\varepsilon=0.2$) & 0.186 & 0.095 [0.080, 0.113] & 27.2 [22.5, 32.4] & 2.2 & +1.5 [-2.7, +5.7] \\
\sys ($\bar\varepsilon=0.1$) & 0.429 & 0.029 [0.023, 0.036] & 18.3 [14.5, 22.7] & 1.7 & +0.5 [-1.7, +2.9] \\
\bottomrule
\end{tabular}
}{Mistral-NeMo-12B generated
outcomes, with the same definitions as Table~\ref{tab:eval-full-l8}.}{tab:eval-full-m12}
\evalsupporttable{\begin{tabular}{@{}lrrrrr@{}}
\toprule
Method & $\kappa_{\rm prompt}$ & KL$_8$ [95\% CI] & Change [95\% CI] & $U$ & Checker $\Delta$ (pp) \\
\midrule
\rtext & 1.000 & 0.000 [0.000, 0.000] & 0.0 [0.0, 0.0] & 8.3 & 69.3 \\
\rzero & 0.000 & 0.156 [0.143, 0.170] & 18.7 [14.3, 23.7] & 5.4 & +2.5 [-0.3, +5.7] \\
EPIC & 0.153 & 0.081 [0.073, 0.089] & 17.0 [12.3, 22.3] & 5.1 & +1.2 [-1.8, +4.3] \\
CacheBlend & 0.177 & 0.082 [0.074, 0.091] & 16.9 [12.9, 21.2] & 6.2 & +0.8 [-2.2, +4.2] \\
RelayCaching & 0.337 & 0.080 [0.072, 0.088] & 14.7 [10.4, 19.8] & 6.7 & +2.0 [-0.5, +4.9] \\
\sysfull & 0.153 & 0.062 [0.054, 0.070] & 13.0 [9.3, 17.3] & 5.4 & +0.8 [-1.2, +2.8] \\
\sys ($\bar\varepsilon=0.2$) & 0.551 & 0.018 [0.016, 0.021] & 8.9 [5.8, 12.7] & 8.1 & -0.2 [-2.0, +1.6] \\
\sys ($\bar\varepsilon=0.1$) & 0.773 & 0.009 [0.007, 0.010] & 5.7 [3.5, 8.2] & 7.9 & +0.0 [-1.2, +1.3] \\
\bottomrule
\end{tabular}
}{Qwen3-32B generated outcomes
(evaluated last), with the same definitions as
Table~\ref{tab:eval-full-l8}.}{tab:eval-full-q32}

The ranking advantage persists under broader output measures. EPIC's
whole-continuation KL divided by \sysfull's is 1.57, 2.05, 1.55,
1.48, and 1.36 across models. The corresponding argmax-disagreement
ratios are 1.26, 1.37, 1.18, 1.22, and 1.14. CacheBlend's ratios are
1.45--2.07 for whole-continuation KL on the first four models and
1.29 on Qwen3-32B. These robustness metrics compress the magnitude of the
first-eight-token comparison, while retaining its ranking. They do not
convert the fixed operating points into tuned baseline frontiers.

\subsection{Answer Classes and Capped Responses}\label{app:eval-answers}

A generation is unanswered if it reaches the reader cap or has no
extractable answer. Every other generation is represented by its exact
extracted string. Answer change counts unequal classes over all paired
prompts. Two unanswered generations match, while a transition between
an answered and unanswered generation counts as a change. This avoids
silently discarding truncation, but it also means that formatting can
contribute to exact-string change.

The earlier long-cap debate calibration observed terminating responses
ending by about 1,462 tokens and a roughly 6\% nonterminating tail.
It motivated explicit truncation accounting. That pilot does not imply
that the campaign's shorter 512-token cap captures every valid answer;
the campaign therefore reports cap-hit and unanswered rates separately.

\evalsupporttable{\begin{tabular}{@{}lrrrrr@{}}
\toprule
Model & Method & Both answered [95\% CI] & Pairs & Normalised change & TEXT-only / method-only / neither \\
\midrule
Llama-3.1-8B & \rzero & 29.0 [22.9, 35.3] & 479 & 34.2 & 36 / 43 / 38 \\
Llama-3.1-8B & EPIC & 21.8 [16.8, 27.0] & 496 & 26.3 & 19 / 40 / 41 \\
Llama-3.1-8B & CacheBlend & 20.3 [15.9, 25.1] & 492 & 25.2 & 23 / 36 / 45 \\
Llama-3.1-8B & RelayCaching & 20.9 [16.4, 25.9] & 492 & 24.2 & 23 / 31 / 50 \\
Llama-3.1-8B & \sysfull & 17.9 [13.3, 22.8] & 496 & 21.8 & 19 / 32 / 49 \\
Llama-3.1-8B & \sys ($\bar\varepsilon=0.2$) & 17.0 [12.4, 21.9] & 495 & 22.1 & 20 / 36 / 45 \\
Llama-3.1-8B & \sys ($\bar\varepsilon=0.1$) & 11.4 [7.9, 15.4] & 500 & 15.6 & 15 / 26 / 55 \\
\midrule
Qwen2.5-7B & \rzero & 33.0 [26.9, 39.0] & 554 & 34.1 & 7 / 18 / 17 \\
Qwen2.5-7B & EPIC & 32.1 [26.1, 37.9] & 555 & 33.2 & 6 / 19 / 16 \\
Qwen2.5-7B & CacheBlend & 35.4 [28.9, 41.1] & 557 & 36.7 & 4 / 22 / 13 \\
Qwen2.5-7B & RelayCaching & 29.5 [23.1, 35.6] & 553 & 30.7 & 8 / 17 / 18 \\
Qwen2.5-7B & \sysfull & 32.6 [26.5, 38.2] & 555 & 33.6 & 6 / 15 / 20 \\
Qwen2.5-7B & \sys ($\bar\varepsilon=0.2$) & 32.4 [26.3, 38.0] & 553 & 32.7 & 8 / 13 / 22 \\
Qwen2.5-7B & \sys ($\bar\varepsilon=0.1$) & 29.6 [23.7, 35.5] & 554 & 30.5 & 7 / 16 / 19 \\
\midrule
Qwen3-14B & \rzero & 14.2 [10.3, 18.6] & 551 & 17.1 & 7 / 22 / 16 \\
Qwen3-14B & EPIC & 11.9 [8.0, 16.5] & 553 & 14.1 & 5 / 18 / 20 \\
Qwen3-14B & CacheBlend & 11.4 [8.0, 15.2] & 553 & 13.4 & 5 / 20 / 18 \\
Qwen3-14B & RelayCaching & 9.1 [6.0, 13.0] & 549 & 11.2 & 9 / 11 / 27 \\
Qwen3-14B & \sysfull & 9.9 [6.9, 13.4] & 555 & 12.1 & 3 / 19 / 19 \\
Qwen3-14B & \sys ($\bar\varepsilon=0.2$) & 7.3 [4.6, 10.1] & 551 & 9.7 & 7 / 14 / 24 \\
Qwen3-14B & \sys ($\bar\varepsilon=0.1$) & 3.8 [2.0, 6.1] & 555 & 5.5 & 3 / 9 / 29 \\
\midrule
Mistral-NeMo-12B & \rzero & 38.8 [32.4, 45.5] & 564 & 41.4 & 16 / 16 / 0 \\
Mistral-NeMo-12B & EPIC & 30.5 [25.1, 36.1] & 568 & 32.4 & 12 / 11 / 5 \\
Mistral-NeMo-12B & CacheBlend & 29.2 [23.5, 35.1] & 569 & 31.5 & 11 / 13 / 3 \\
Mistral-NeMo-12B & RelayCaching & 32.9 [26.7, 39.2] & 568 & 35.1 & 12 / 11 / 5 \\
Mistral-NeMo-12B & \sysfull & 24.3 [19.9, 29.3] & 572 & 26.2 & 8 / 10 / 6 \\
Mistral-NeMo-12B & \sys ($\bar\varepsilon=0.2$) & 24.4 [19.9, 29.6] & 570 & 26.8 & 10 / 13 / 3 \\
Mistral-NeMo-12B & \sys ($\bar\varepsilon=0.1$) & 16.8 [13.0, 21.2] & 577 & 18.3 & 3 / 9 / 7 \\
\midrule
Qwen3-32B & \rzero & 15.2 [11.6, 19.8] & 538 & 17.9 & 6 / 23 / 26 \\
Qwen3-32B & EPIC & 13.7 [9.5, 18.7] & 540 & 15.5 & 4 / 23 / 26 \\
Qwen3-32B & CacheBlend & 14.1 [10.8, 18.0] & 538 & 15.5 & 6 / 18 / 31 \\
Qwen3-32B & RelayCaching & 11.2 [7.7, 15.5] & 535 & 13.7 & 9 / 18 / 31 \\
Qwen3-32B & \sysfull & 10.3 [7.2, 14.4] & 542 & 12.3 & 2 / 19 / 30 \\
Qwen3-32B & \sys ($\bar\varepsilon=0.2$) & 8.1 [5.0, 11.9] & 540 & 8.1 & 4 / 5 / 44 \\
Qwen3-32B & \sys ($\bar\varepsilon=0.1$) & 4.8 [2.8, 7.2] & 541 & 4.9 & 3 / 5 / 44 \\
\bottomrule
\end{tabular}
}{Answer-rule sensitivity. Both-answered
change conditions on uncapped extracted answers from both methods;
its paired denominator is printed. Normalised change uses the full
own-class population after string normalization. The final column counts
prompts answered only by \rtext, only by the compared method, or by
neither. Intervals are task-cluster 95\% intervals.}{tab:eval-answer-rules}

Conditioning on both responses being answered lowers Llama's full-reuse
change rate from 36.6\% to 29.0\%, and its budget-0.1 rate from
16.4\% to 11.4\%. The corresponding full-reuse rates become
33.0\% on Qwen2.5-7B, 14.2\% on Qwen3-14B, and 38.8\% on Mistral-NeMo-12B.
String normalization changes the all-prompt rate by at most about
2.4 percentage points. These alternatives preserve the broad ranking
pattern. The both-answered population is outcome-dependent, so it is a
sensitivity analysis rather than a replacement estimand. An executor can
also produce an answer on a prompt for which \rtext was unanswered;
this need not be an accuracy gain.

\evalsupporttable{\begin{tabular}{@{}lrrrrr@{}}
\toprule
Model & Method & Stored (\%) & Cap-wrong (\%) & Correct cap/no-answer & Cap-wrong $\Delta$ vs TEXT [95\% CI] \\
\midrule
Llama-3.1-8B & \rtext & 49.7 & 47.5 & 13 & --- \\
Llama-3.1-8B & \rzero & 49.7 & 47.5 & 13 & +0.0 [-3.9, +4.2] \\
Llama-3.1-8B & EPIC & 50.2 & 48.7 & 9 & +1.2 [-1.3, +3.6] \\
Llama-3.1-8B & CacheBlend & 50.3 & 48.5 & 11 & +1.0 [-2.0, +4.0] \\
Llama-3.1-8B & RelayCaching & 49.7 & 47.5 & 13 & +0.0 [-2.6, +2.7] \\
Llama-3.1-8B & \sysfull & 50.2 & 48.0 & 13 & +0.5 [-1.9, +2.9] \\
Llama-3.1-8B & \sys ($\bar\varepsilon=0.2$) & 48.7 & 46.8 & 11 & -0.7 [-3.3, +2.0] \\
Llama-3.1-8B & \sys ($\bar\varepsilon=0.1$) & 49.3 & 47.8 & 9 & +0.3 [-1.8, +2.4] \\
\midrule
Qwen2.5-7B & \rtext & 40.1 & 38.9 & 7 & --- \\
Qwen2.5-7B & \rzero & 38.8 & 38.4 & 2 & -0.5 [-3.9, +2.7] \\
Qwen2.5-7B & EPIC & 37.9 & 37.1 & 5 & -1.8 [-5.2, +1.4] \\
Qwen2.5-7B & CacheBlend & 39.6 & 38.9 & 4 & +0.0 [-3.3, +3.3] \\
Qwen2.5-7B & RelayCaching & 39.3 & 38.8 & 3 & -0.2 [-2.9, +2.5] \\
Qwen2.5-7B & \sysfull & 38.8 & 37.9 & 5 & -1.0 [-4.3, +2.1] \\
Qwen2.5-7B & \sys ($\bar\varepsilon=0.2$) & 39.9 & 39.4 & 3 & +0.5 [-2.8, +3.7] \\
Qwen2.5-7B & \sys ($\bar\varepsilon=0.1$) & 41.1 & 40.4 & 4 & +1.5 [-1.1, +4.2] \\
\midrule
Qwen3-14B & \rtext & 70.6 & 69.5 & 7 & --- \\
Qwen3-14B & \rzero & 74.8 & 74.3 & 3 & +4.9 [+2.0, +7.9] \\
Qwen3-14B & EPIC & 73.2 & 72.3 & 5 & +2.9 [+0.0, +5.8] \\
Qwen3-14B & CacheBlend & 72.3 & 71.0 & 8 & +1.5 [-1.0, +4.2] \\
Qwen3-14B & RelayCaching & 70.0 & 69.0 & 6 & -0.5 [-2.6, +1.5] \\
Qwen3-14B & \sysfull & 71.6 & 70.6 & 6 & +1.2 [-0.6, +3.1] \\
Qwen3-14B & \sys ($\bar\varepsilon=0.2$) & 71.6 & 70.8 & 5 & +1.3 [-0.3, +3.1] \\
Qwen3-14B & \sys ($\bar\varepsilon=0.1$) & 71.1 & 70.0 & 7 & +0.5 [-1.0, +2.0] \\
\midrule
Mistral-NeMo-12B & \rtext & 52.5 & 51.8 & 4 & --- \\
Mistral-NeMo-12B & \rzero & 56.2 & 56.0 & 1 & +4.2 [-1.5, +10.4] \\
Mistral-NeMo-12B & EPIC & 55.0 & 54.7 & 2 & +2.9 [-1.8, +7.8] \\
Mistral-NeMo-12B & CacheBlend & 55.2 & 55.2 & 0 & +3.4 [+0.0, +6.9] \\
Mistral-NeMo-12B & RelayCaching & 55.9 & 55.5 & 2 & +3.7 [-1.2, +8.8] \\
Mistral-NeMo-12B & \sysfull & 54.0 & 53.7 & 2 & +1.8 [-1.8, +5.4] \\
Mistral-NeMo-12B & \sys ($\bar\varepsilon=0.2$) & 54.0 & 53.9 & 1 & +2.0 [-2.2, +6.3] \\
Mistral-NeMo-12B & \sys ($\bar\varepsilon=0.1$) & 53.0 & 52.7 & 2 & +0.8 [-1.4, +3.3] \\
\midrule
Qwen3-32B & \rtext & 69.3 & 68.3 & 6 & --- \\
Qwen3-32B & \rzero & 71.8 & 71.2 & 4 & +2.9 [+0.3, +5.7] \\
Qwen3-32B & EPIC & 70.5 & 70.0 & 3 & +1.7 [-1.0, +4.7] \\
Qwen3-32B & CacheBlend & 70.2 & 69.1 & 6 & +0.8 [-1.8, +3.8] \\
Qwen3-32B & RelayCaching & 71.3 & 70.2 & 7 & +1.9 [-0.3, +4.3] \\
Qwen3-32B & \sysfull & 70.2 & 69.5 & 4 & +1.2 [-0.6, +2.9] \\
Qwen3-32B & \sys ($\bar\varepsilon=0.2$) & 69.1 & 68.1 & 6 & -0.2 [-2.0, +1.6] \\
Qwen3-32B & \sys ($\bar\varepsilon=0.1$) & 69.3 & 68.3 & 6 & +0.0 [-1.5, +1.4] \\
\bottomrule
\end{tabular}
}{Checker and truncation sensitivity.
Stored accuracy reproduces the report's dataset-checker outcomes.
Cap-wrong accuracy additionally requires an uncapped extractable answer.
The count column identifies stored-correct responses removed by that
rule. The final column gives its paired difference from the corresponding
cap-wrong \rtext baseline, with a task-cluster 95\% interval.
These sensitivity calculations use the same frozen execution records.}{tab:eval-accuracy-sensitivity}

Some stored checker outcomes mark a capped response correct. Consequently,
the report's accuracy values cannot be described as treating every
unanswered response as wrong. Table~\ref{tab:eval-accuracy-sensitivity}
retains the stored values and separately applies that conservative rule.
The latter changes \rtext accuracy from 49.7\% to 47.5\% on Llama,
40.1\% to 38.9\% on Qwen2.5-7B, 70.6\% to 69.5\% on Qwen3-14B, 52.5\%
to 51.8\% on Mistral-NeMo-12B, and 69.3\% to 68.3\% on Qwen3-32B. The paired
\sys-versus-\rtext intervals remain small relative to the variation
in answer change. We do not infer application-quality improvement from
either scoring convention.

\subsection{Dataset and Sender-Answer Effects}

Each dataset table reports absolute \rtext accuracy and paired
checker-accuracy differences. Online dataset populations are 163 GSM8K
prompts over 21 tasks, 144 MMLU over 21, 102 MATH over 14,
130 HotpotQA over 18, and 57 GAIA over six. Qwen3-32B is missing three
MMLU prompts. Bootstrap draws are clustered within each dataset's own
tasks. GAIA has too few task clusters for a useful interval comparison;
its point estimates are retained without such an interpretation.
A star marks a pointwise 95\% interval excluding zero; a dagger marks
a contrast surviving the report's within-model Holm family.

\evalsupporttable{\begin{tabular}{@{}lrrrrr@{}}
\toprule
Method & GSM8K & MMLU & MATH & HotpotQA & GAIA \\
\midrule
\rtext & 65.0 \% & 41.7 \% & 45.1 \% & 57.7 \% & 15.8 \% \\
\rzero & +5.5 [+0.5, +11.3]$\ast$ & +0.0 [-9.1, +11.4] & -5.9 [-14.8, +3.8] & -3.1 [-12.9, +9.1] & +1.8  \\
EPIC & +5.5 [+2.3, +9.5]$\dagger$ & -2.1 [-8.5, +3.3] & -2.0 [-9.7, +6.2] & -0.8 [-4.8, +4.3] & +0.0  \\
CacheBlend & +3.7 [+0.0, +8.8] & +1.4 [-4.1, +7.2] & -2.9 [-11.1, +5.4] & -0.8 [-6.7, +5.5] & +0.0  \\
RelayCaching & +3.1 [-1.7, +9.1] & -2.1 [-8.5, +4.5] & -3.9 [-16.7, +6.2] & +1.5 [-4.4, +9.9] & +0.0  \\
\sysfull & +2.5 [-1.4, +6.8] & +1.4 [-3.3, +5.8] & -3.9 [-11.1, +3.6] & +0.0 [-3.9, +5.2] & +1.8  \\
\sys ($\bar\varepsilon=0.2$) & +0.6 [-3.7, +5.1] & +0.7 [-3.1, +4.3] & -1.0 [-8.5, +8.6] & -4.6 [-7.6, -1.4]$\ast$ & -1.8  \\
\sys ($\bar\varepsilon=0.1$) & +3.7 [+1.1, +7.4]$\ast$ & +1.4 [-2.2, +4.0] & -5.9 [-13.1, +2.0] & -2.3 [-6.1, +1.6] & -1.8  \\
\bottomrule
\end{tabular}
}{Llama-3.1-8B checker accuracy by
dataset: \rtext absolute percent; other rows are differences in points.
Intervals are pointwise task-cluster 95\% intervals. GAIA entries are
point estimates only.}{tab:eval-dataset-l8}
\evalsupporttable{\begin{tabular}{@{}lrrrrr@{}}
\toprule
Method & GSM8K & MMLU & MATH & HotpotQA & GAIA \\
\midrule
\rtext & 17.2 \% & 51.4 \% & 29.4 \% & 70.8 \% & 26.3 \% \\
\rzero & +2.5 [-1.7, +7.6] & -1.4 [-9.0, +5.2] & +1.0 [-3.6, +5.6] & -4.6 [-12.0, +3.7] & -8.8  \\
EPIC & +0.0 [-5.2, +6.3] & -2.1 [-7.8, +3.4] & +1.0 [-4.6, +7.3] & -3.1 [-11.4, +4.6] & -12.3  \\
CacheBlend & +1.2 [-3.1, +6.3] & +0.0 [-6.7, +6.8] & +2.0 [-4.9, +8.8] & -1.5 [-10.3, +7.5] & -8.8  \\
RelayCaching & +1.8 [-2.2, +6.2] & +1.4 [-4.0, +5.8] & -2.9 [-9.2, +2.2] & -5.4 [-12.7, +2.7] & +0.0  \\
\sysfull & +0.0 [-4.5, +5.1] & +0.7 [-5.7, +6.1] & -1.0 [-7.3, +6.0] & -5.4 [-14.2, +3.8] & -1.8  \\
\sys ($\bar\varepsilon=0.2$) & +1.8 [-2.6, +7.3] & +1.4 [-4.9, +7.8] & +1.0 [-4.2, +6.4] & -3.8 [-12.6, +5.6] & -3.5  \\
\sys ($\bar\varepsilon=0.1$) & +0.6 [-3.8, +5.5] & +2.8 [-1.1, +7.4] & +0.0 [-8.1, +6.9] & +0.0 [-8.5, +8.0] & +1.8  \\
\bottomrule
\end{tabular}
}{Qwen2.5-7B checker accuracy by
dataset; definitions follow Table~\ref{tab:eval-dataset-l8}.}{tab:eval-dataset-q7}
\evalsupporttable{\begin{tabular}{@{}lrrrrr@{}}
\toprule
Method & GSM8K & MMLU & MATH & HotpotQA & GAIA \\
\midrule
\rtext & 93.3 \% & 51.4 \% & 67.6 \% & 83.8 \% & 29.8 \% \\
\rzero & +3.7 [+1.1, +6.4]$\ast$ & +11.8 [+4.4, +19.6]$\dagger$ & +0.0 [-10.3, +11.9] & +1.5 [-2.9, +7.1] & +0.0  \\
EPIC & +3.7 [+1.1, +6.4]$\ast$ & +4.9 [-2.3, +11.8] & +1.0 [-7.7, +11.8] & +1.5 [-2.0, +6.8] & -1.8  \\
CacheBlend & +1.2 [-1.5, +4.1] & +2.8 [-2.3, +7.6] & +2.9 [-5.1, +13.3] & +0.8 [-3.5, +6.3] & +0.0  \\
RelayCaching & +1.8 [-0.8, +4.8] & +1.4 [-2.8, +5.4] & -3.9 [-10.4, +2.5] & -1.5 [-5.8, +1.6] & -5.3  \\
\sysfull & +1.8 [-1.2, +5.1] & +2.8 [-0.8, +6.8] & +2.0 [-5.1, +11.8] & -1.5 [-4.0, +0.0] & -1.8  \\
\sys ($\bar\varepsilon=0.2$) & +1.2 [-0.9, +3.8] & +2.1 [-1.4, +5.7] & +0.0 [-5.2, +5.9] & +0.8 [-2.1, +4.4] & +0.0  \\
\sys ($\bar\varepsilon=0.1$) & +1.2 [-1.0, +3.9] & +0.7 [-2.3, +3.7] & +0.0 [-5.7, +5.2] & +0.8 [+0.0, +2.5] & -1.8  \\
\bottomrule
\end{tabular}
}{Qwen3-14B checker accuracy by
dataset; definitions follow Table~\ref{tab:eval-dataset-l8}.}{tab:eval-dataset-q14}
\evalsupporttable{\begin{tabular}{@{}lrrrrr@{}}
\toprule
Method & GSM8K & MMLU & MATH & HotpotQA & GAIA \\
\midrule
\rtext & 66.3 \% & 37.5 \% & 35.3 \% & 73.8 \% & 33.3 \% \\
\rzero & -4.3 [-10.9, +2.7] & +20.1 [+6.0, +35.2]$\ast$ & +3.9 [-3.3, +12.3] & +2.3 [-5.0, +11.0] & -12.3  \\
EPIC & -1.8 [-5.5, +2.8] & +11.8 [-0.9, +26.2] & +5.9 [-1.2, +14.9] & -0.8 [-7.4, +6.7] & -7.0  \\
CacheBlend & -0.6 [-3.9, +3.3] & +9.0 [+0.0, +18.1] & +4.9 [-1.0, +12.5] & +0.8 [-6.0, +7.8] & -3.5  \\
RelayCaching & -3.1 [-7.5, +1.3] & +16.7 [+3.3, +31.6]$\ast$ & +5.9 [+1.1, +12.0]$\ast$ & +0.8 [-6.4, +7.1] & -10.5  \\
\sysfull & -1.8 [-5.9, +2.1] & +4.9 [-4.5, +15.0] & +5.9 [-1.0, +14.5] & +0.0 [-7.7, +7.2] & -1.8  \\
\sys ($\bar\varepsilon=0.2$) & -0.6 [-4.0, +2.9] & +10.4 [+0.0, +20.8] & +2.9 [-7.1, +12.9] & -1.5 [-6.7, +3.8] & -10.5  \\
\sys ($\bar\varepsilon=0.1$) & +1.2 [-1.8, +4.8] & +0.0 [-6.7, +7.4] & +2.0 [-3.2, +7.7] & +0.8 [+0.0, +2.3] & -3.5  \\
\bottomrule
\end{tabular}
}{Mistral-NeMo-12B checker
accuracy by dataset; definitions follow Table~\ref{tab:eval-dataset-l8}.}{tab:eval-dataset-m12}
\evalsupporttable{\begin{tabular}{@{}lrrrrr@{}}
\toprule
Method & GSM8K & MMLU & MATH & HotpotQA & GAIA \\
\midrule
\rtext & 96.3 \% & 42.6 \% & 63.7 \% & 82.3 \% & 38.6 \% \\
\rzero & +1.8 [-1.2, +6.6] & +3.5 [-5.4, +11.8] & +4.9 [-2.4, +13.3] & +3.8 [+0.8, +8.0]$\ast$ & -5.3  \\
EPIC & +1.2 [-2.9, +6.4] & +6.4 [-0.9, +13.6] & +2.9 [-5.4, +11.4] & -1.5 [-4.7, +1.4] & -8.8  \\
CacheBlend & +1.2 [-2.9, +6.4] & +2.8 [-5.4, +11.7] & +2.9 [-7.0, +14.6] & +0.0 [-2.0, +2.3] & -7.0  \\
RelayCaching & +0.0 [-1.9, +1.6] & +4.3 [-3.1, +11.6] & +7.8 [+0.0, +17.9] & +0.0 [-2.0, +2.3] & -3.5  \\
\sysfull & +0.6 [-2.8, +3.3] & +2.1 [-3.3, +7.0] & +2.9 [-2.6, +9.3] & +0.0 [-2.4, +2.0] & -3.5  \\
\sys ($\bar\varepsilon=0.2$) & -0.6 [-2.1, +0.0] & +2.8 [-2.2, +8.0] & -2.0 [-8.1, +3.0] & -0.8 [-3.3, +1.8] & -1.8  \\
\sys ($\bar\varepsilon=0.1$) & +0.6 [+0.0, +1.7] & +0.7 [-2.6, +4.7] & -2.0 [-5.7, +0.0] & +0.0 [-2.0, +2.3] & +0.0  \\
\bottomrule
\end{tabular}
}{Qwen3-32B checker accuracy by
dataset; definitions follow Table~\ref{tab:eval-dataset-l8}.
The MMLU population is 141 prompts.}{tab:eval-dataset-q32}

Pooled accuracy averages movements of different signs across datasets.
Across the four exploratory models, the only repair-method dataset
contrast that survives the report's within-model multiplicity
correction is EPIC on Llama GSM8K. No individual dataset has
established equivalence at the pooled five-point margin.
The complete per-dataset, per-message-type, and sender-conditioned
statistics remain in the accompanying numerical tables.

\begin{figure*}[t]
\centering
\includegraphics[width=\textwidth]{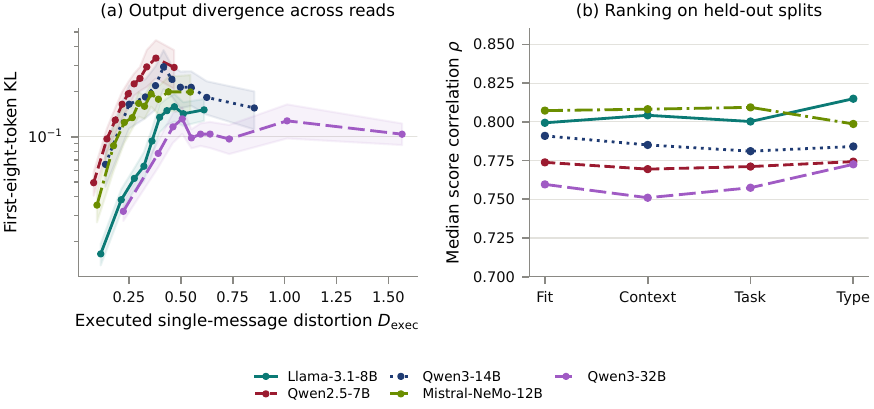}
\caption{Executed distortion versus output KL$_8$ and scorer-rank
correlation across five models.}
\label{fig:eval-metric-transfer}
\end{figure*}

Across-read divergence increases through the lower-distortion region
on Llama, Qwen2.5-7B, and Mistral-NeMo-12B, but saturates or decreases in the upper bins.
Both Qwen3 models have weak pooled trends despite useful within-prompt
plan ordering (Figure~\ref{fig:eval-metric-transfer}a). The profile
key-norm generations give the same qualitative distinction: pooled
$\rho(D,{\rm KL}_8)$ is 0.63, 0.38, 0.18, 0.38, and 0.11.
This profile population contains 643 single-message prompts and seven
non-text plans per model. It differs from the online scorer-plan
population used in the main text. Amplitude-stratified correlations
remain low on the Qwen3 models, so a heavy amplitude tail alone does
not explain their weak pooled relationship. Answer-change correlations
are weaker still. We leave this model dependence as an empirical limit
of translating representation error into output error.

\section{Controller and Allocation Diagnostics}\label{app:eval-contract-details}

\subsection{Online Queues and Lookup Replay}

Online runs initialize six separate queues per model, one per part,
variant, link, and budget. Each receiver prompt selects all its segments
at the current queue value and then updates once. Link replay uses one
continuous queue over the ordered concatenation of those parts.
It uses the same predictions but has a different queue history. The
reported data do not include a controller rerun on the single-message
subset. Filtering online decisions to single-message prompts therefore
provides a selected-population calibration check, not a replay of the
single-message traffic stream.

\evalsupporttable{\begin{tabular}{@{}lrrrrrr@{}}
\toprule
Model & $\bar\varepsilon$ & Mean $\hat D$ & Online $D_{\rm tab}$ [95\% CI] & Replay & $v$, all (\%) & $v$, single (\%) \\
\midrule
Llama-3.1-8B & 0.1 & 0.104 & 0.107 [0.096, 0.120] & 0.103 & 2.1 & 1.6 \\
Llama-3.1-8B & 0.2 & 0.206 & 0.209 [0.195, 0.225] & 0.204 & 11.1 & 8.2 \\
Llama-3.1-8B & 0.3 & 0.305 & 0.313 [0.298, 0.329] & 0.309 & 34.8 & 28.3 \\
Qwen2.5-7B & 0.1 & 0.102 & 0.110 [0.102, 0.119] & 0.108 & 1.5 & 1.4 \\
Qwen2.5-7B & 0.2 & 0.202 & 0.215 [0.204, 0.226] & 0.212 & 8.5 & 7.0 \\
Qwen2.5-7B & 0.3 & 0.300 & 0.311 [0.299, 0.323] & 0.311 & 30.0 & 29.3 \\
Qwen3-14B & 0.1 & 0.102 & 0.108 [0.088, 0.131] & 0.106 & 6.1 & 4.8 \\
Qwen3-14B & 0.2 & 0.205 & 0.204 [0.174, 0.237] & 0.201 & 9.7 & 7.7 \\
Qwen3-14B & 0.3 & 0.293 & 0.290 [0.259, 0.324] & 0.289 & 18.6 & 13.2 \\
Mistral-NeMo-12B & 0.1 & 0.103 & 0.106 [0.095, 0.118] & 0.102 & 2.7 & 1.6 \\
Mistral-NeMo-12B & 0.2 & 0.204 & 0.212 [0.197, 0.227] & 0.207 & 12.8 & 9.3 \\
Mistral-NeMo-12B & 0.3 & 0.304 & 0.319 [0.303, 0.335] & 0.315 & 34.8 & 32.4 \\
Qwen3-32B & 0.1 & 0.090 & 0.088 [0.076, 0.101] & 0.088 & 8.0 & 6.2 \\
Qwen3-32B & 0.2 & 0.179 & 0.180 [0.156, 0.203] & 0.179 & 17.4 & 13.2 \\
Qwen3-32B & 0.3 & 0.218 & 0.214 [0.186, 0.241] & 0.214 & 21.1 & 16.4 \\
\bottomrule
\end{tabular}
}{Budget and realised-tail diagnostics.
Online columns use 751 segments (748 on Qwen3-32B); replay is the full-corpus
continuous lookup replay. $v$ is the percentage exceeding the predicted
cap 0.35 in table-realised distortion, shown for all segments and for
single-message prompts. Only the online mean has a task-cluster 95\% interval; replay columns
are descriptive aggregate results.}{tab:eval-contract-full}

Table~\ref{tab:eval-contract-full} reports predictions, lookup responses, and
cap exceedances together. The largest online positive
absolute budget excess is approximately 0.019, on Mistral-NeMo-12B at budget 0.3;
the largest relative excess is 10.3\%, on Qwen2.5-7B at budget 0.1.
Those maxima occur in different cells. Qwen3-32B remains below its
nominal allowance at every budget, so describing all cells as matching
the budget within a symmetric relative error would obscure this slack.

At budget 0.2, observed post-update queue maxima are 1.24, 0.68,
1.71, 1.20, and 1.29; means are 0.62, 0.29, 0.67, 0.52, and 0.38.
The corresponding stored weights $W$ are 15.48, 17.67, 12.39,
12.39, and 7.74. Continuous replay maxima are 1.25, 0.71, 1.72,
1.23, and 1.29. These are finite traces, each online part having at
most 100 prompts, rather than a stability proof or a measured analytic
backlog bound. The deterministic result in
Appendix~\ref{app:design-analysis} addresses a different, explicitly
specified event schedule.

\evalsupporttable{\begin{tabular}{@{}lrrrrr@{}}
\toprule
Model & $\bar\varepsilon$ & All single-message & Physical repair & $\sum D_{\rm exec}/\sum\hat D$, all & Physical only \\
\midrule
Llama-3.1-8B & 0.1 & 441 & 322 & 0.964 & 0.964 \\
Llama-3.1-8B & 0.2 & 441 & 389 & 0.961 & 0.957 \\
Qwen2.5-7B & 0.1 & 441 & 380 & 1.042 & 1.033 \\
Qwen2.5-7B & 0.2 & 441 & 347 & 1.044 & 1.028 \\
Qwen3-14B & 0.1 & 441 & 202 & 0.879 & 0.878 \\
Qwen3-14B & 0.2 & 441 & 278 & 0.849 & 0.821 \\
Mistral-NeMo-12B & 0.1 & 441 & 336 & 0.932 & 0.932 \\
Mistral-NeMo-12B & 0.2 & 441 & 398 & 0.987 & 0.981 \\
Qwen3-32B & 0.1 & 438 & 139 & 0.863 & 0.863 \\
Qwen3-32B & 0.2 & 438 & 185 & 0.904 & 0.914 \\
\bottomrule
\end{tabular}
}{Executed calibration on single-message
prompts under the existing online queue history. All-single-message
columns retain text/zero aliases; physical-only columns retain only
original repair executions. Ratios are ratios of summed distortions,
not means of per-prompt ratios. Joining execution with the selected
lookup confirms $D_{\rm exec}=D_{\rm tab}$ to numerical tolerance
on this population. No controller is rerun for this table.}{tab:eval-selected}

The all-single-message ratios in Table~\ref{tab:eval-selected} range
from 0.85 to 1.04. They differ from the approximately unbiased
full-corpus ratios because the selected populations differ. This
variation, together with the within-bin errors, is relevant to the
conditional-calibration assumption: an aggregate ratio near one is not
sufficient evidence that every selected-action subgroup is calibrated.

\subsection{Fixed-Plan Mixtures and Policy Variants}

For every fixed plan we form its mean table distortion and summed
message cost on common coverage, including integer token rounding.
The lower convex hull permits mixtures independent of read identity.
Its interpolation matches distortion in expectation. This hindsight
comparator is not the optimal causal policy in the cost theorem and
does not satisfy an imposed per-read cap. Conversely, \sys respects
a predicted cap and faces a finite action grid. Their difference combines
allocation, cap restrictions, profile error, and available rungs.
A matched-cap comparator would be needed to isolate those effects
completely.

Giving the planner the true amplitude changes replay distortion at
budget 0.2 from 0.204 to 0.202 on Llama-3.1-8B, 0.212 to 0.206 on Qwen2.5-7B,
0.201 to 0.190 on Qwen3-14B, 0.207 to 0.200 on Mistral-NeMo-12B, and 0.179 to
0.205 on Qwen3-32B. This is a conservative prediction error:
the deployed predictor buys extra repair and leaves the budget slack.
The virtual queue regulates predicted spending; it does not remove
this bias. The recorded recomputation-priced and cap-only variants are
included in the accompanying full ablation table.

Loose budgets expose the full-reuse option: Qwen2.5-7B routes
approximately 69\% of segments to \rzero at budget 0.3.

The two-search planner agrees with the recorded brute-force plan on
99.8--100\% of ordinary budgeted decisions. Llama's cap-only
agreement is lower, about 84\%, where zero-price ties can select
different plan identifiers. Plan agreement alone does not quantify
objective regret. A complete integer-grid regret distribution,
restricted-depth controller comparison, cap sweep, control-weight and
ordering sweeps, and sender-keyed replay are not present in the frozen
report. We therefore draw no additional conclusions from those planned
analyses.

\section{Repair Structure and Execution Consistency}\label{app:eval-mechanism-details}
\label{app:eval-mechanisms}

\subsection{Depth Profiles and Length Buckets}

A shallow execution leaves the full-reuse contribution of every deeper
layer unchanged; this follows directly from causal slicing.

Length bucketing changes the response on Llama-3.1-8B. At full depth and fraction
0.2, residuals across its five buckets are
0.575, 0.423, 0.365, 0.313, and 0.309.
For Qwen3-14B they are 0.488, 0.481, 0.498, 0.502, and 0.542.
A fixed fraction of a short message selects fewer absolute tokens and
provides fewer positions over which to concentrate the repair budget.
The Llama-3.1-8B trend does not imply that longer messages have smaller absolute
distortion; it concerns the fraction of their amplitude remaining.
The longest Qwen3-14B bucket has only 77 segments and should be interpreted
with that sample size.

\evalsupporttable{\begin{tabular}{@{}lrrrr@{}}
\toprule
Model & $\Phi$: sums & Read mean & Winsorised & Split-half max $|\Delta\Phi|$ \\
\midrule
Llama-3.1-8B & 0.381 & 0.375 & 0.378 & 0.018 \\
Qwen2.5-7B & 0.334 & 0.323 & 0.330 & 0.041 \\
Qwen3-14B & 0.493 & 0.461 & 0.484 & 0.208 \\
Mistral-NeMo-12B & 0.440 & 0.421 & 0.435 & 0.027 \\
Qwen3-32B & 0.504 & 0.516 & 0.518 & 0.047 \\
\bottomrule
\end{tabular}
}{Profile aggregation sensitivity at
fraction 0.2. Full-depth columns compare the ratio of sums, mean
per-segment ratio, and an amplitude-winsorised calculation at p99.
Split-half is the largest absolute profile difference in the
reported diagnostic.}{tab:eval-profile-robust}

The population statistic matters most on Qwen3-14B: its full-depth
$\Phi(0.2)$ is 0.493 as a ratio of sums, 0.461 as a per-segment mean,
and 0.484 under the reported winsorisation. The maximum split-half
difference is 0.208 there, versus approximately 0.02--0.05 elsewhere.
We use the design's ratio of sums consistently while retaining this
sensitivity. A stable pooled transfer statistic does not imply uniform
per-read or split-half stability.

\subsection{Residuals on Recomputed Cells}

For a full-depth plan, partition distortion into cells left stale,
$S$, and recomputed cells, $R$. Then $D=S+R$. The stale contribution
is exactly the full-reuse distortion mass outside the selected token
set. The excess of the measured residual over that mass belongs to
recomputed cells; their prior hidden states have already mixed fresh
and stale context. This gives a direct physical interpretation of why
capturing 78--83\% of amplitude at fraction 0.2 does not remove that
same percentage of distortion.

\evalsupporttable{\begin{tabular}{@{}lrrrrr@{}}
\toprule
Model & $S/A$ & $R/A$ & $D/A$ & $R/(A-S)$ (\%) & $R/D$ (\%) \\
\midrule
Llama-3.1-8B & 0.222 & 0.158 & 0.381 & 20.4 & 41.6 \\
Qwen2.5-7B & 0.224 & 0.111 & 0.334 & 14.2 & 33.1 \\
Qwen3-14B & 0.208 & 0.285 & 0.493 & 36.0 & 57.7 \\
Mistral-NeMo-12B & 0.219 & 0.221 & 0.440 & 28.3 & 50.2 \\
Qwen3-32B & 0.171 & 0.333 & 0.504 & 40.2 & 66.1 \\
\bottomrule
\end{tabular}
}{Full-depth residual decomposition at
scorer fraction 0.2. All columns are ratios of sums over profile
segments. $R/(A-S)$ measures the fraction of the selected tokens'
original full-reuse distortion retained after recomputation; $R/D$
is their contribution to the final residual.}{tab:eval-residual}

At fraction 0.2, recomputed cells retain 14--40\% of their original
full-reuse distortion and contribute 33--66\% of the final residual
across the five models. On Qwen3-14B and Qwen3-32B, they account for
more than half of that residual. Their hidden states attend to still-stale
KV entries, so selecting high-error tokens does not necessarily remove
their original error. This dependency motivates \sys's executed-repair
profile rather than subtracting selected token scores. The decomposition
describes the measured plans, not a lower bound for every scorer or
repair scheme: a different selection changes both stale predecessors
and recomputed hidden states.

Raw partial repair occasionally increases distortion relative to full
reuse. The fraction of profile (segment, plan) rows with $D>1.05A$
is 0.001\%, 0.002\%, 0.081\%, 0.343\%, and 0.164\% across
models, with maximum ratios 1.08, 1.17, 2.11, 2.19, and 2.09.
These rows span the scorer and key-norm grids; a segment can contribute
multiple rows. No such increase occurs for complete recomputation.
Monotonicity is therefore imposed on the fitted population profile and
is not a property claimed for every individual execution.

\subsection{Causal Slicing and Multi-Message Interaction}

\evalsupporttable{\begin{tabular}{@{}lrrr@{}}
\toprule
Model & Direct checks & Max relative error & Same repair set (\%) \\
\midrule
Llama-3.1-8B & 7616 & 4.7e-16 & 100 \\
Qwen2.5-7B & 7616 & 4.4e-16 & 100 \\
Qwen3-14B & 7598 & 4.4e-16 & 100 \\
Mistral-NeMo-12B & 7610 & 4.4e-16 & 100 \\
Qwen3-32B & 7616 & 4.4e-16 & 100 \\
\bottomrule
\end{tabular}
}{Direct checks of
Equation~\eqref{eq:design-slicing}. Each check compares an explicit
partial-depth execution with the layer-composed result using the same
token set and reference quantities. Errors are at floating-point
round-off; the number of direct checks is printed per model.}{tab:eval-slicing}

Table~\ref{tab:eval-slicing} validates the executor identity. Its
maximum relative discrepancy is below $5\times10^{-16}$ across
7,598--7,616 direct checks per model.
It does not imply that one segment's profile is unaffected by another
segment's plan. Those are different execution comparisons.

\evalsupporttable{\begin{tabular}{@{}lrrrrrr@{}}
\toprule
Model & $n$ (0.1) & $>1.25$ (\%) & p90 ratio & $n$ (0.2) & $>1.25$ (\%) & p90 ratio \\
\midrule
Llama-3.1-8B & 145 & 4.8 & 1.13 & 155 & 1.3 & 1.04 \\
Qwen2.5-7B & 153 & 7.2 & 1.18 & 155 & 0.0 & 1.05 \\
Qwen3-14B & 90 & 18.9 & 1.45 & 146 & 8.2 & 1.11 \\
Mistral-NeMo-12B & 139 & 9.4 & 1.18 & 155 & 5.8 & 1.07 \\
Qwen3-32B & 77 & 32.5 & 2.00 & 119 & 24.4 & 1.78 \\
\bottomrule
\end{tabular}
}{Two-message interactions under online
NVLink plans. Each budget group prints the eligible prompt count,
percentage with $\sum D_{\rm exec}/\sum D_{\rm tab}>1.25$, and p90
of that ratio. Prompts whose segments both use \rtext have zero
lookup distortion and are excluded from the ratio denominator.
There are 155 two-message prompts per model before that exclusion.}{tab:eval-interactions}

The interaction ratio has median one in every cell, but its upper tail
is model- and budget-dependent (Table~\ref{tab:eval-interactions}).
At budget 0.1, 18.9\% of eligible Qwen3-14B prompts and 32.5\% of
eligible Qwen3-32B prompts exceed the lookup sum by more than 25\%. The corresponding rates at budget 0.2 are 8.2\% and 24.4\%.
\sysfull's matching fixed-plan execution agrees with its own lookup
by construction. That control checks bookkeeping; it is not independent
evidence that mixed plans compose. These measurements delimit the
full-corpus surrogate cost comparison.

\section{Prediction and Held-Out Generalization}\label{app:eval-prediction}

\subsection{Shared Ranking and Profile Transfer}

\evalsupporttable{\begin{tabular}{@{}lrrrrrrr@{}}
\toprule
Model & Shared order & Scorer fit & Context & Task & Type & Key norm fit & Max $|\log(\Phi_{\rm held}/\Phi_{\rm fit})|$ \\
\midrule
Llama-3.1-8B & 0.990 & 0.799 & 0.804 & 0.800 & 0.815 & 0.577 & 0.014 \\
Qwen2.5-7B & 0.960 & 0.774 & 0.769 & 0.771 & 0.774 & 0.329 & 0.007 \\
Qwen3-14B & 0.985 & 0.791 & 0.785 & 0.781 & 0.784 & 0.236 & 0.004 \\
Mistral-NeMo-12B & 0.983 & 0.807 & 0.808 & 0.809 & 0.799 & 0.492 & 0.008 \\
Qwen3-32B & 0.981 & 0.760 & 0.751 & 0.757 & 0.773 & 0.107 & 0.004 \\
\bottomrule
\end{tabular}
}{Transfer diagnostics. Shared order is the
mean Spearman correlation of true token distortion between readers of
the same profile message. Scorer columns are median within-segment
correlations with true token distortion; key norm is the profile-fit
median. The final column is the largest pooled scorer-profile log
transfer error across the three holdouts, not a per-plan worst-case
error.}{tab:eval-transfer}

Table~\ref{tab:eval-transfer} and
Figure~\ref{fig:eval-metric-transfer}(b) separate two reasons a sender
can rank once. First, different readers of a message largely agree on
which tokens carry full-reuse distortion. Second, the learned sender
score maintains its correlation on contexts, tasks, and the unseen
verification type. The key-norm baseline is less consistent, with fit
medians 0.58, 0.33, 0.24, 0.49, and 0.11.

The scorer's inputs mix content statistics with structural features.
Permutation importance is dominated by an early-group key norm on
Llama-3.1-8B (0.53). On the other four models, message length has importance
0.37, 0.49, 0.21, and 0.52, with relative position contributing
0.28, 0.19, 0.20, and 0.19. Norm and attention statistics also
contribute. Importance under correlated features is not causal
attribution, so we do not ascribe all ranking gains to a particular
sender statistic.

Pooled scorer-profile transfer log errors are at most 0.014, 0.007,
0.004, 0.008, and 0.004 on the five models. The corresponding
mean per-read absolute log discrepancies are approximately
0.09--0.10, 0.06--0.07, 0.04--0.05, 0.07--0.08, and 0.04.
These summaries pool the profiled nonzero plans. They support stability
of the aggregate response over the tested shifts; they do not bound
every plan or read. Holdouts are drawn within this task and context
construction.

\subsection{Amplitude and Selected-Action Calibration}

Giving the predictor true amplitude reduces plan-level mean absolute
log error from 0.18/0.21/0.27/0.23/0.26 to
0.08/0.06/0.04/0.07/0.04. The remaining profile error is smaller
than the amplitude error. With deployed predictions, median relative
plan error is 0.14--0.22 and p90 is 0.37--0.64. Thus, approximately
unbiased aggregate calibration coexists with substantial pointwise
uncertainty. On selected online non-text segments at budget 0.2,
aggregate $D_{\rm tab}/\hat D$ ratios are
1.02, 1.06, 0.99, 1.04, and 1.00. Selected-action deciles vary more:
Qwen3-14B ranges from about 0.77 to 1.50, while Qwen3-32B ranges from 0.79 to
1.36. Text segments are excluded from these nonzero ratios but remain
in budget means and output statistics.

These diagnostics identify where a realised contract needs further
support. A queue driven by predictions cannot observe and compensate
for a biased $D_{\rm tab}-\hat D$ residual. The conditional expectation
assumption in Appendix~\ref{app:design-analysis} is stronger than
agreement of these pooled ratios. Our empirical claim is the measured
finite-population tracking in the stated stream setting.

\section{Runtime, Transport, and Resource Accounting}\label{app:eval-accounting}

\subsection{Message Cells and Whole-Prompt Work}

\evalsupporttable{\begin{tabular}{@{}lrrrrr@{}}
\toprule
Model & Method & $\kappa_{\rm prompt}$ & $\kappa_{\rm agg}$ & Mean row ratio & Summed row ratio \\
\midrule
Llama-3.1-8B & \rtext & 1.000 & 1.000 & 1.000 & 1.000 \\
Llama-3.1-8B & \rzero & 0.000 & 0.000 & 0.587 & 0.604 \\
Llama-3.1-8B & EPIC & 0.153 & 0.151 & 0.650 & 0.664 \\
Llama-3.1-8B & CacheBlend & 0.203 & 0.203 & 0.671 & 0.684 \\
Llama-3.1-8B & RelayCaching & 0.355 & 0.353 & 0.733 & 0.744 \\
Llama-3.1-8B & \sysfull & 0.153 & 0.151 & 0.650 & 0.664 \\
Llama-3.1-8B & \sys ($\bar\varepsilon=0.2$) & 0.212 & 0.152 & 0.659 & 0.664 \\
Llama-3.1-8B & \sys ($\bar\varepsilon=0.1$) & 0.454 & 0.330 & 0.744 & 0.735 \\
\midrule
Qwen2.5-7B & \rtext & 1.000 & 1.000 & 1.000 & 1.000 \\
Qwen2.5-7B & \rzero & 0.000 & 0.000 & 0.627 & 0.681 \\
Qwen2.5-7B & EPIC & 0.153 & 0.152 & 0.683 & 0.729 \\
Qwen2.5-7B & CacheBlend & 0.211 & 0.211 & 0.705 & 0.748 \\
Qwen2.5-7B & RelayCaching & 0.359 & 0.357 & 0.760 & 0.795 \\
Qwen2.5-7B & \sysfull & 0.153 & 0.152 & 0.683 & 0.729 \\
Qwen2.5-7B & \sys ($\bar\varepsilon=0.2$) & 0.083 & 0.049 & 0.648 & 0.697 \\
Qwen2.5-7B & \sys ($\bar\varepsilon=0.1$) & 0.261 & 0.167 & 0.695 & 0.734 \\
\midrule
Qwen3-14B & \rtext & 1.000 & 1.000 & 1.000 & 1.000 \\
Qwen3-14B & \rzero & 0.000 & 0.000 & 0.643 & 0.692 \\
Qwen3-14B & EPIC & 0.153 & 0.152 & 0.697 & 0.739 \\
Qwen3-14B & CacheBlend & 0.192 & 0.192 & 0.711 & 0.752 \\
Qwen3-14B & RelayCaching & 0.350 & 0.348 & 0.767 & 0.799 \\
Qwen3-14B & \sysfull & 0.153 & 0.152 & 0.697 & 0.739 \\
Qwen3-14B & \sys ($\bar\varepsilon=0.2$) & 0.364 & 0.336 & 0.757 & 0.796 \\
Qwen3-14B & \sys ($\bar\varepsilon=0.1$) & 0.667 & 0.596 & 0.861 & 0.876 \\
\midrule
Mistral-NeMo-12B & \rtext & 1.000 & 1.000 & 1.000 & 1.000 \\
Mistral-NeMo-12B & \rzero & 0.000 & 0.000 & 0.629 & 0.692 \\
Mistral-NeMo-12B & EPIC & 0.154 & 0.152 & 0.685 & 0.739 \\
Mistral-NeMo-12B & CacheBlend & 0.192 & 0.192 & 0.700 & 0.751 \\
Mistral-NeMo-12B & RelayCaching & 0.351 & 0.348 & 0.758 & 0.799 \\
Mistral-NeMo-12B & \sysfull & 0.154 & 0.152 & 0.685 & 0.739 \\
Mistral-NeMo-12B & \sys ($\bar\varepsilon=0.2$) & 0.186 & 0.127 & 0.679 & 0.731 \\
Mistral-NeMo-12B & \sys ($\bar\varepsilon=0.1$) & 0.429 & 0.331 & 0.756 & 0.794 \\
\midrule
Qwen3-32B & \rtext & 1.000 & 1.000 & 1.000 & 1.000 \\
Qwen3-32B & \rzero & 0.000 & 0.000 & 0.614 & 0.654 \\
Qwen3-32B & EPIC & 0.153 & 0.152 & 0.673 & 0.707 \\
Qwen3-32B & CacheBlend & 0.177 & 0.177 & 0.682 & 0.715 \\
Qwen3-32B & RelayCaching & 0.337 & 0.335 & 0.743 & 0.770 \\
Qwen3-32B & \sysfull & 0.153 & 0.152 & 0.673 & 0.707 \\
Qwen3-32B & \sys ($\bar\varepsilon=0.2$) & 0.551 & 0.638 & 0.841 & 0.875 \\
Qwen3-32B & \sys ($\bar\varepsilon=0.1$) & 0.773 & 0.790 & 0.913 & 0.927 \\
\bottomrule
\end{tabular}
}{Computation accounting on online receiver
prompts. $\kappa_{\rm prompt}$ is the mean message-cell fraction;
$\kappa_{\rm agg}$ is the ratio of summed repaired cells to summed
message cells. Mean row ratio averages each prompt's query-row ratio
to \rtext; summed row ratio divides total query rows by total \rtext
query rows. Policy rows include aliases and text exits. These work
quantities do not use measured timing.}{tab:eval-compute}

The distinction between prompt-weighted and aggregate work is material.
Long messages can receive more repair than short ones. For Qwen3-14B at
budget 0.2, the mean message-cell fraction is about 0.364, while the
aggregate fraction is about 0.497. The appropriate estimator therefore
depends on whether the question concerns a typical prompt or total
recomputation. Query-row counts additionally include private context
and baseline detection work. They count executed token--layer units;
attention over longer key sequences can still cost more per unit.

\subsection{Receiver Timing and Hardware}

\evalsupporttable{\begin{tabular}{@{}lrrrrr@{}}
\toprule
Model & Method & Physical prompts & Mean ms & Median ms & Paired time / TEXT \\
\midrule
Llama-3.1-8B & \rtext & 596 & 60.7 & 38.7 & 1.000 \\
Llama-3.1-8B & \rzero & 596 & 44.8 & 28.5 & 0.738 \\
Llama-3.1-8B & EPIC & 596 & 45.4 & 27.7 & 0.748 \\
Llama-3.1-8B & CacheBlend & 596 & 49.1 & 30.8 & 0.809 \\
Llama-3.1-8B & RelayCaching & 596 & 53.9 & 35.6 & 0.889 \\
Llama-3.1-8B & \sysfull & 596 & 45.7 & 28.0 & 0.753 \\
Llama-3.1-8B & \sys ($\bar\varepsilon=0.2$) & 537 & 44.7 & 28.0 & 0.748 \\
Llama-3.1-8B & \sys ($\bar\varepsilon=0.1$) & 467 & 48.5 & 31.2 & 0.757 \\
\midrule
Qwen2.5-7B & \rtext & 596 & 104.0 & 71.7 & 1.000 \\
Qwen2.5-7B & \rzero & 596 & 80.9 & 46.8 & 0.778 \\
Qwen2.5-7B & EPIC & 596 & 83.5 & 49.5 & 0.803 \\
Qwen2.5-7B & CacheBlend & 596 & 87.2 & 53.9 & 0.839 \\
Qwen2.5-7B & RelayCaching & 596 & 92.6 & 60.4 & 0.890 \\
Qwen2.5-7B & \sysfull & 596 & 83.8 & 49.9 & 0.806 \\
Qwen2.5-7B & \sys ($\bar\varepsilon=0.2$) & 490 & 85.6 & 48.8 & 0.810 \\
Qwen2.5-7B & \sys ($\bar\varepsilon=0.1$) & 533 & 82.6 & 50.6 & 0.790 \\
\midrule
Qwen3-14B & \rtext & 99 & 107.0 & 65.4 & 1.000 \\
Qwen3-14B & \rzero & 99 & 94.2 & 67.1 & 0.881 \\
Qwen3-14B & EPIC & 99 & 91.7 & 62.3 & 0.857 \\
Qwen3-14B & CacheBlend & 99 & 97.0 & 66.1 & 0.907 \\
Qwen3-14B & RelayCaching & 99 & 105.2 & 75.1 & 0.983 \\
Qwen3-14B & \sysfull & 99 & 91.9 & 62.6 & 0.859 \\
Qwen3-14B & \sys ($\bar\varepsilon=0.2$) & 65 & 89.4 & 63.2 & 0.867 \\
Qwen3-14B & \sys ($\bar\varepsilon=0.1$) & 51 & 100.5 & 64.0 & 0.873 \\
\midrule
Mistral-NeMo-12B & \rtext & 199 & 83.6 & 56.0 & 1.000 \\
Mistral-NeMo-12B & \rzero & 199 & 78.4 & 56.4 & 0.937 \\
Mistral-NeMo-12B & EPIC & 199 & 74.5 & 51.2 & 0.890 \\
Mistral-NeMo-12B & CacheBlend & 199 & 79.1 & 56.5 & 0.946 \\
Mistral-NeMo-12B & RelayCaching & 199 & 85.0 & 62.6 & 1.016 \\
Mistral-NeMo-12B & \sysfull & 199 & 74.7 & 51.2 & 0.893 \\
Mistral-NeMo-12B & \sys ($\bar\varepsilon=0.2$) & 183 & 73.6 & 52.5 & 0.898 \\
Mistral-NeMo-12B & \sys ($\bar\varepsilon=0.1$) & 162 & 69.8 & 51.2 & 0.892 \\
\midrule
Qwen3-32B & \rtext & 593 & 216.3 & 135.0 & 1.000 \\
Qwen3-32B & \rzero & 593 & 167.4 & 88.0 & 0.774 \\
Qwen3-32B & EPIC & 593 & 160.6 & 93.9 & 0.743 \\
Qwen3-32B & CacheBlend & 593 & 164.5 & 96.6 & 0.761 \\
Qwen3-32B & RelayCaching & 593 & 175.9 & 105.3 & 0.813 \\
Qwen3-32B & \sysfull & 593 & 161.1 & 94.3 & 0.745 \\
Qwen3-32B & \sys ($\bar\varepsilon=0.2$) & 267 & 186.8 & 105.5 & 0.874 \\
Qwen3-32B & \sys ($\bar\varepsilon=0.1$) & 216 & 188.6 & 110.3 & 0.819 \\
\bottomrule
\end{tabular}
}{Physical receiver-prefill timing in the eager
quality campaign. Times are measured means/medians in milliseconds;
ratios divide summed method time by summed \rtext time on the same
physical prompts. Llama-3.1-8B and Qwen3-32B use H200 and Qwen2.5-7B uses A100, one process
per GPU on all six parts. Qwen3-14B uses the uncontended H100 part p3
(99 prompts); Mistral-NeMo-12B uses p1 and p5 (199 prompts). Other H100 parts
shared GPUs and are excluded. A \sys row's smaller denominator is
the physically executed repair subpopulation, not the full policy.}{tab:eval-timing}

On Llama-3.1-8B, physical budget-0.2 repair prefills average 44.7\,ms on
537 prompts, versus 59.7\,ms for \rtext on those same prompts;
the paired ratio is 0.748 with interval \ci{0.691}{0.803}.
Across the five models, paired prefill-time ratios of physical repair
executions to \rtext range from 0.75 to 0.90. These timing rows
exclude plans served by another physical execution, including \rtext
exits, and therefore describe the repair subpopulation rather than
whole-policy latency.
The all-prompt \rtext mean is 60.7\,ms and is not the denominator
of that paired ratio. At budget 0.1, the physical repair row contains
467 prompts and averages 48.5\,ms; its paired \rtext mean is
64.1\,ms. This illustrates why unconditional means from different
physical subsets cannot substitute for a policy-wide timing comparison.

Whole-prefill affine fits on uncontended physical executions use query
rows, prompt tokens, and an intercept. Row slopes are
1.64, 3.69, 2.89, 1.68, and 3.48\,$\mu$s; prompt-token coefficients
are 14.3, 19.0, 2.1, 7.9, and 45.7\,$\mu$s. Intercepts are
$-5.7$, $-4.2$, $+14.8$, $+19.7$, and $-37.7$\,ms, with
$R^2=0.92,0.95,0.91,0.91,0.69$. These are descriptive fits over
observed prompt lengths. Structured residuals and the weaker Qwen3-32B fit
preclude treating the coefficients as universal kernel constants or
extrapolating negative intercepts to short prompts. Repricing an
existing decision with these fits does not reoptimize it.

\section{Workload-Level Execution Cost}\label{app:eval-system-details}
\label{app:eval-workflow}

\subsection{Microbenchmark Protocol}

The independent runtime experiment uses Llama-3.1-8B with a static KV
cache, CUDA graphs, and HF SDPA. Each configuration runs one process
on one H200; the reported campaign merges configuration partitions
executed on interactive H200 allocations. There are 20 tasks per
configuration, with fixed 400-token private contexts and 250-token
messages. The grid varies agents $N\in\{3,5,8\}$, rounds
$R\in\{2,3,4\}$, and whether agents execute separately or as one
batch per round. Prefix-cached \rtext is the comparison baseline.
A no-prefix-cache text arm provides context but is not used to compute
reuse speedups.

Fixed-$\kappa$ arms recompute a contiguous content-independent block
of peer-message tokens. They test execution cost and do not run the
learned ranking, amplitude predictor, or virtual queue. Sender KV
content is used only to exercise placement and attention; no generated
answer accuracy is assigned to these arms. An executor consistency gate
compares graph and eager logits and a 12-token greedy continuation.
The run excludes two duplicate configuration groups and one incomplete
group when merging partitions, as recorded in the experiment log.

\evalsupporttable{\begin{tabular}{@{}lrrr@{}}
\toprule
Regime & Agents & Arm & Prefill + merge (ms/task) \\
\midrule
Separate & 3 & \rtext + prefix cache & 218.7 \\
Separate & 3 & Fixed $\kappa=0.2$ & 148.5 \\
Separate & 3 & \rzero & 142.8 \\
Separate & 5 & \rtext + prefix cache & 586.3 \\
Separate & 5 & Fixed $\kappa=0.2$ & 292.8 \\
Separate & 5 & \rzero & 264.6 \\
Separate & 8 & \rtext + prefix cache & 1583.6 \\
Separate & 8 & Fixed $\kappa=0.2$ & 670.9 \\
Separate & 8 & \rzero & 524.8 \\
Batched & 3 & \rtext + prefix cache & 176.7 \\
Batched & 3 & Fixed $\kappa=0.2$ & 97.0 \\
Batched & 3 & \rzero & 85.8 \\
Batched & 5 & \rtext + prefix cache & 520.9 \\
Batched & 5 & Fixed $\kappa=0.2$ & 219.0 \\
Batched & 5 & \rzero & 152.5 \\
Batched & 8 & \rtext + prefix cache & 1499.4 \\
Batched & 8 & Fixed $\kappa=0.2$ & 543.4 \\
Batched & 8 & \rzero & 291.5 \\
\bottomrule
\end{tabular}
}{Runtime microbenchmark at three rounds.
Values are medians over 20 tasks per configuration on one H200, one
process. Prefill includes cache merge. Fixed repair blocks are
execution-cost arms, not \sys policy executions. Network transfer and sender-side
instrumentation are excluded.}{tab:eval-system-full}

At three agents, the task-level prefill-plus-merge cost decreases from
219 to 148\,ms with fixed $\kappa=0.2$ when agents run separately,
and from 177 to 97\,ms when a round is batched. At eight agents,
the batched costs are 1,499\,ms for \rtext, 543\,ms for fixed
$\kappa=0.2$, and 292\,ms for \rzero. At four rounds and eight
agents, the corresponding batched times are 2,592, 879, and
426\,ms. Early private-context prefill is included in these task totals,
which is why their speedups differ from a later round's per-agent
speedup.

\subsection{Decode, Concurrency, and Residency}

The runtime experiment holds generation lengths fixed. Decode is measured
for every arm on the first two tasks; later nonreference-arm decode
costs are taken from the corresponding text arm after the consistency
check. Thus, the experiment measures prefill and merge directly, while
its full-task account isolates their effect under a shared decode cost.
The decode path incurs dense-mask and KV-head replication overhead;
its measured cost is not a hardware lower bound or a production
flash-decode result.

Resident KV capacity is largely unchanged because the receiver still
attends to complete histories. Reuse changes where the KV is produced,
not the number of resident attention positions. The reported sender-KV
lifetime extension is approximately 14--35\,ms at three agents and
up to 0.21\,s in the eight-agent, four-round separate-agent setting.
Energy differences are below 1\% in the representative configurations;
energy combines NVML readings with the shared decode accounting.
These measurements support no energy- or memory-saving claim.

\subsection{Complete-Cache and Stale-Only Transport}

The original microbenchmark transports only KV rows that remain stale.
At three agents, three rounds, full reuse therefore moves 12 peer-message
payloads, or 375\,MiB per task. Fixed $\kappa=0.2$ moves about
80\% of those bytes. In contrast, the design in
Section~\ref{sec:costmodel} transfers complete message caches for
every cache-based plan. The two payload rules are distinct; assigning
the stale-only speedup to the complete-cache policy would underprice
partial repair.

\evalsupporttable{\begin{tabular}{@{}lrrrrr@{}}
\toprule
Arm & Compute (ms) & Stale KV (MiB) & Full KV (MiB) & Crossover stale/full (Gb/s) & 100 GbE speedup stale/full \\
\midrule
\rzero & 13.21 & 62.5 & 62.5 & 41.0 / 41.0 & 1.41 / 1.41 \\
$\kappa=0.1$ & 13.80 & 56.3 & 62.5 & 38.7 / 43.0 & 1.40 / 1.36 \\
$\kappa=0.2$ & 14.29 & 50.0 & 62.5 & 35.9 / 44.8 & 1.41 / 1.33 \\
$\kappa=0.35$ & 15.25 & 40.5 & 62.5 & 31.6 / 48.8 & 1.39 / 1.27 \\
$\kappa=0.51$ & 18.45 & 30.5 & 62.5 & 33.9 / 69.6 & 1.24 / 1.10 \\
\bottomrule
\end{tabular}
}{Communication sensitivity for one
receiver of two 250-token Llama messages. Compute is measured prefill
plus stale-row merge on the H200 graph path. The original stale-only
payload is compared with the design's 62.5\,MiB complete payload.
Crossover and 100\,Gb/s speedup use additive payload/bandwidth,
with text transport included and no overlap or RTT. Full-cache rows
are recalculations of transport, not new full-page placement timings.}{tab:eval-communication-full}

Table~\ref{tab:eval-communication-full} preserves the original
stale-only measurements and explicitly reprices complete-cache transfer.
For fixed $\kappa=0.2$, the crossover rises from 35.9 to
44.8\,Gb/s; 100\,Gb/s speedup decreases from 1.41\xx to
1.33\xx. Complete-page placement could add further cost beyond the
measured stale-row merge. The main figure accordingly labels this as a
compute-plus-transport projection rather than an integrated policy
measurement.

The report also measures prefill curves for all five models on an A100,
with new-token counts 15, 55, 115, 255, 515, and 1,030, batch sizes
one and eight, and seven repetitions. Its per-model stale-only
projections interpolate at each model's mean executed repair fraction
and scale merge by KV bytes. Their fast-link speedups are
2.3, 2.8, 2.0, 2.4, and 1.7\xx. These are interpolated fixed-work
projections, not measured runs of each model's adaptive decisions.
Recorded link experiments include PCIe
measurements and H100 point-to-point NVLink near 128\,GB/s; the
394\,GB/s H200 value comes from an earlier transfer measurement.
Nominal link presets, earlier measured channels, and contemporaneous
receiver timings are identified separately in the accompanying data.

\subsection{Loaded Prefill-Pool Protocol}\label{app:eval-serving}

We replay 127 held-out, single-message GSM8K reads from 21 tasks with
Llama-3.1-8B in a prefill-pool harness. Prefix-cached \rtext and \sys
share Poisson arrivals across seven load levels and three seeds.
Goodput counts SLO-meeting requests per second; each run fixes its
TTFT SLO at three times its unloaded \rtext median (128.5\,ms on the
primary A100 run). \sys's prediction, complete-KV transfer, and
repair are timed; sender scoring and later decoding are outside the
receiver pool, which serves one prefill at a time.
Beyond the primary A100 run, a same-GPU A100 run gives 1.26\xx and
2.02\xx goodput at 0.7 and 0.85 times its \rtext capacity.

Extreme ratios beyond \rtext's capacity
reflect queue buildup, not proportional per-request speedup. The A100
runs shared a node; request-bootstrap intervals do not capture queue
dependence. Continuous batching and full-task throughput are not
measured.

\section{Pilot Studies Informing the Design}\label{app:eval-pilots}

Pilot results establish the earlier motivation and compare candidate
signals. Each setting below has its own model, population, generation
cap, and selector target. They are not pooled with the five-model
campaign, and their accuracy numbers do not describe its message
corpus. The initial debate pilot used a first-order-damage-trained
scorer; Figure~\ref{fig:teaser} uses the \sys scorer. The
campaign uses the normalized read-weighted value-error target of
Section~\ref{sec:ranking}.

\subsection{Choosing Read-Weighted Value Distortion}

\paragraph{Setting.}
Llama-3.1-8B, three-agent GSM8K debate, 300 receiver executions
(273 scored), 270,630 tokens, and a 1,536-token generation cap.
The study compares token-level signals against first-order output
damage under full reuse.

Within-receiver Spearman correlation is 0.755 for attention-weighted
value deviation, 0.67 for attention alone, 0.60 for squared value
shift, 0.59 for key cosine deviation, 0.53 for squared key shift,
and 0.56 for key norm. The value-deviation correlation remains
0.44 after controlling for attention. Sender-side prediction reaches
0.796 correlation for the value-deviation target, compared with
0.711 for first-order damage. These results motivate a target that
combines representation change with the reader's attention and is
learnable from sender features.

Summing raw representation distortion across receivers does not predict
output KL well in that pilot ($\rho=0.02$), while summed absolute
first-order damage reaches 0.76. This distinction motivated a normalized
read contract and direct validation of its relationship to outputs,
rather than interpreting raw cache distance as task damage.

\subsection{Why Context Distance Was Considered}

\paragraph{Setting.}
Llama-8B, 300 messages, twelve strongly distinct persona contexts,
90,210 message tokens; the target is unweighted, position-independent
key shift, not the campaign's read-weighted value distortion.

Between-message and context-pair effects explain approximately 52\%
and 32\% of log-shift variation. A sensitivity-and-distance
regression gives coefficients about 1.02 and 1.03 with $R^2=0.68$.
A boosted model using measured sensitivity achieves $R^2=0.83$ and
$\rho=0.88$; using predicted sensitivity gives $R^2=0.75$ and
$\rho=0.82$, with leave-one-context-out median $\rho=0.78$.
These results support that pilot target under its persona variation.
They do not establish amplitude predictability for
Equation~\eqref{eq:design-distortion}, whose target and context
construction differ from this pilot.

\subsection{Token Selection and Accuracy in Debate}

\paragraph{Setting.}
Llama-8B, three-agent GSM8K debate on 300 questions, 900 second-round
receivers, 1,536-token cap, with capped responses treated as unanswered.
The principal sensitivity pilot uses a first-order-damage-trained sender
scorer; P7b and P8b use the \sys scorer. The pilot repairs through stopping layer 18 (zero-indexed),
unless a full-depth arm is explicitly identified. Its cache spans include
the reader's own prior answer as well as peer messages.

\begin{figure*}[t]
\centering
\includegraphics[width=\textwidth]{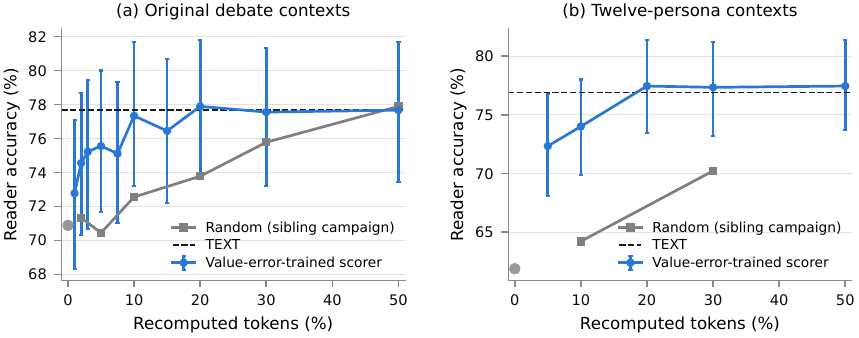}
\caption{Debate-pilot accuracy versus repair fraction in the original
and twelve-persona context pools.}
\label{fig:eval-pilot-fractions}
\end{figure*}

The damage-trained ranked tenth yields 77.4\% accuracy versus
77.7\% for \rtext and 70.9\% for full reuse. Its paired difference
from \rtext is approximately $-0.2$ points \ci{-2.7}{2.2}; answer
change decreases from 25.8\% to 17.7\%. These are the pilot numbers
used for the selection-rule comparisons in the introduction. The held-out
question subset gives
$-0.3$ points \ci{-3.5}{2.8}, whose interval is not contained in
that pilot's three-point equivalence margin.

The \sys scorer at fraction 0.1 yields 77.3\%
accuracy and 18.6\% answer change. Its paired accuracy difference
from \rtext is $-0.3$ points \ci{-2.7}{2.0}, within this pilot's
three-point equivalence margin. Figure~\ref{fig:teaser} uses this
operating point, and Figure~\ref{fig:eval-pilot-fractions} shows its
fraction curve separately. In the original contexts it reaches
74.6\%, 75.6\%, 77.3\%, and 77.9\% at fractions 0.02,
0.05, 0.10, and 0.20, versus 77.7\% for \rtext. The agreement
between the two selectors supports sender-side selection.

At fraction 0.1 in the sensitivity pilot, raw key norm achieves
76.6\%, prefix selection 73.7\%, random selection
71.4--72.6\% across two seeds, and the lowest-ranked selection
70.7--71.1\%, close to full reuse. Ranked minus key norm is
$+0.9$ points \ci{-1.1}{3.0}, but reduces answer change by
2.8 points \ci{0.7}{5.0}. Random selection first enters the pilot's
three-point margin at approximately half the tokens. This supports
selection as the important small-budget choice; it does not establish
that the trained scorer always improves task accuracy over key norm.

Full reuse breaks 110 previously correct answers and fixes 49, giving
a net loss of 61. Of the broken answers, 63 terminate with an incorrect
answer and 47 are runaway responses. The net loss can also be
partitioned into 48 capped and 13 terminating-wrong outcomes, or by
matched answer flows into 33 runaway and 28 silent net losses.
These are gross-transition and net-category counts, respectively;
using the 63/110 fraction to characterize the entire net loss would
mix denominators. Accuracy falls for all three debate roles under full
reuse. This is the accuracy-sensitive setting behind the motivation;
its result is not transferred to the campaign where pooled accuracy
behaves differently.

\subsection{Token Patterns and Receiver-Side Baselines}

\paragraph{Setting.}
Token-level studies use 120 Llama-8B GSM8K receivers (83,175 tokens),
90 MMLU-8B receivers, and 45 Qwen2.5-7B receivers, with 256-token
caps and teacher-forced damage labels. The corrected baseline
accuracy comparison instead uses 300 GSM8K receivers and a
1,536-token cap.

The most damaging tenth of tokens contains 55\%, 76\%, and 57\%
of first-order damage in the three token-level cells. The first position
decile is enriched, as are line starts; the reader's own prior answer
has 1.5--2.6 times the per-token damage of peer messages. Key-norm
correlations with damage are 0.52, 0.41, and 0.50, compared with
approximately 0.32--0.38 for influence alone. Combining features
raises sender-only predictive performance. These short-cap studies
support representation and ranking observations; their accuracy
measurements are not compared with the corrected long-cap debate.

In the 300-receiver long-cap baseline study, a sender-ranked tenth
matches the reported 74.3\% full-prefill accuracy and prefills
2.56\xx faster in the eager loop; a receiver layer-8 probe gives
2.04\xx. RelayCaching's reimplemented deviation/influence rule
selects about 31\% of tokens, yields 75.3\%, and prefills
1.89\xx faster than full prefill. Its hidden-state transport is not
charged in that pilot timing. The corresponding ranked-versus-relay
prefill ratio is about 1.36\xx, with no resolved accuracy difference.
These are mechanism reimplementations under a common loop, not
measurements of the external systems' complete runtimes.

Early studies also show a model-dependent value-cosine valley, in the
middle layers of Llama and deeper in Qwen2.5. Their token-agreement
and query-row evidence motivated profiling repair depth rather than
fixing one schedule for every model. The full campaign's fixed
RelayCaching schedule therefore remains a comparison limitation.

\subsection{Risk Prediction and Earlier Sharing Studies}

\paragraph{Setting.}
The risk study uses Llama-8B debate, 900 receivers (833 scored),
222 pre-transfer features, and teacher-forced divergence at thirteen
repair rungs. Earlier prompt-sharing and degradation-prediction
studies additionally cover Llama-8B/70B and Qwen agentic task cells;
their populations, targets, and caps differ from the main campaign.

Content features predict per-receiver KL with correlation 0.50--0.55,
whereas receiver-state features give 0.07--0.13. KL itself has
answer-change AUROC only 0.45--0.55 across rungs. Receiver-state
signals can predict answer changes with AUROC 0.70--0.82 without
predicting KL comparably well. Per-receiver Lagrangian allocation
reduces the threshold-exceedance tail by 10--30\% but changes mean
error by only 3--4\%. This motivates keeping representation distortion
and answer-level risk as separate quantities.

Earlier layer-sharing experiments found that layer depth explains much
of transferability, with strong direction dependence across donor and
receiver prompts. Layer-block sharing on real prompts produced only
1.05--1.18\xx fair speedups at quarter-depth coverage, and some
apparent answer rescues were consistent with persona leakage. In
static-persona prediction, persona-pair identity accounted for much of
the apparent predictive power. Heterogeneous donor quality supplied
useful routing signal in some agentic cells, including a ten-point BFCL
improvement, but did not provide a general answer-risk model. These
studies motivated the larger context pool, held-out contexts, and a
representation-level contract. They do not provide an additional
application test of the current planner.
\space

\end{document}